\documentclass[10pt,twocolumn,letterpaper]{article}

\usepackage[pagenumbers]{cvpr}   %

\usepackage{algorithm}   %
\usepackage{listings}    %
\usepackage{xcolor}      %
\usepackage[T1]{fontenc}
\usepackage{inconsolata}
\usepackage{booktabs}            %
\usepackage{tabularx}            %

\usepackage{longtable}
\usepackage{float}

\newcommand\themethod{Aardvark{}}

\usepackage{amsthm}

\definecolor{cvprblue}{rgb}{0.21,0.49,0.74}
\usepackage[pagebackref,breaklinks,colorlinks,allcolors=cvprblue]{hyperref}
\usepackage[capitalize]{cleveref}
\AtBeginDocument{
\crefname{figure}{Fig.}{Fig.}%
\Crefname{figure}{Fig.}{Fig.}%
\crefname{table}{Tab.}{Tab.}%
\Crefname{table}{Tab.}{Tab.}%
\crefname{section}{Sec.}{Sec.}%
\Crefname{section}{Sec.}{Sec.}%
\crefname{equation}{Eq.}{Eq.}%
\Crefname{equation}{Eq.}{Eq.}%
\crefname{algorithm}{Alg.}{Alg.}%
\Crefname{algorithm}{Alg.}{Alg.}%
}

\ifdefined\pdfsuppressptexinfo\pdfsuppressptexinfo=-1 \fi

\def\confName{CVPR}
\def\confYear{2027}

\title{Residualization simplifies medical image generation}

\author{
Ruirui Huang \quad
Cheng Jiang \quad
Yiwei Lyu \quad
Akhil Kondepudi \quad
Chenhui Zhao \\
Akshay T Rao \quad 
Soumyanil Banerjee \quad 
Todd Hollon \\
University of Michigan\\
{\tt\small \{ahrr,tocho\}@umich.edu}\\[4pt]
{\small \url{https://ruiruihuangannie.github.io/aardvark/}}
}

\begin{document}
\maketitle
\begin{abstract}

Volumetric medical images share substantial anatomical structure across patients, yet conventional diffusion and flow-based models learn to generate both shared anatomy and patient-specific variation from noise, increasing modeling complexity and reducing training efficiency. Registering anatomical atlases to individual images provides an explicit reference for this shared structure. Our key insight is that subtracting this registered atlas yields a smoother, less complex residual manifold for generative learning. We introduce Aardvark, an Atlas-Anchored Residual DiT framework that replaces full-image generation with atlas-relative residual prediction and incorporates persistent atlas conditioning and residual connections throughout the transformer. Across six volumetric MRI and CT datasets spanning the head, chest, and abdomen, Aardvark reduces mean FID by 52.0\% and achieves 5.17$\times$ higher coverage and 4.94$\times$ higher density compared with a flow-matching baseline. Aardvark also achieves higher generative quality with fewer training steps and smaller models. Our findings highlight the value of anatomical priors not merely as conditioning signals, but as a means to simplify the generative learning problem itself.
\end{abstract}

\begin{figure}
    \centering
    \includegraphics[width=\linewidth]{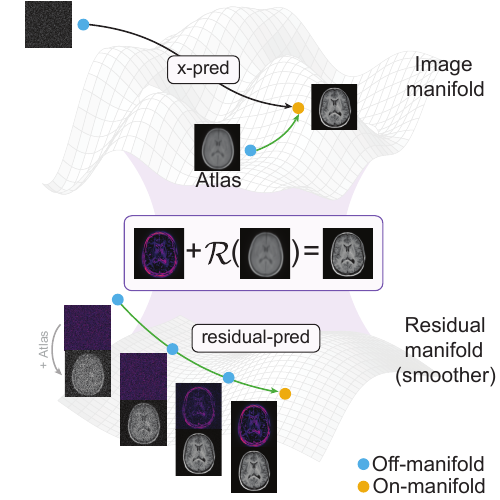}
    \caption{
    \textbf{The Residual Manifold Hypothesis.}
    Conventional generative models learn to synthesize full images from noise on a complex image manifold (top, black arrow). By subtracting a patient-specific registered anatomical atlas, we reformulate generation on a smoother, less complex residual manifold (bottom). The green arrows illustrate how \textit{residualization} reformulates the full image generation task into a simpler residual generation task.
    }
    \label{fig:1}
\end{figure}

\section{Introduction}
\label{sec:intro}

\begin{figure*}[!t]
    \centering
    \includegraphics[width=\linewidth]{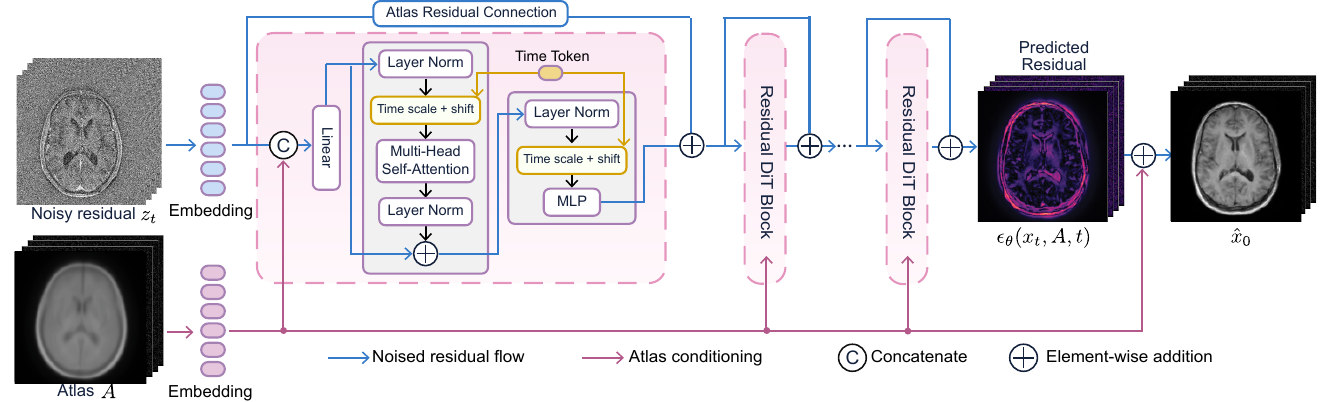}
    \caption{{\bf Atlas-Anchored Residual DiT architecture.} 
    The target image is represented as a residual with respect to a population atlas. 
    The noisy residual and atlas are embedded separately and fused in the first block. 
    The original atlas tokens are then concatenated along the feature dimension, at corresponding spatial positions, in each subsequent block as a form of anchoring.
    The generated residual is added to the atlas to obtain the generated image.    
    }
    \label{fig:2}
    
\end{figure*}

One of the central challenges in generative learning for medical imaging is determining what a model must learn and what can be specified in advance. Conventional diffusion and flow-based generative models \cite{Ho2020DDPM, Lipman2023FlowMatching, Liu2023RectifiedFlow, Peebles2023DiT} learn to synthesize both shared anatomy and patient-specific variation from noise \cite{Ho2020DDPM, Lipman2023FlowMatching, Peebles2023DiT}. This increases the complexity of the generative task and limits training efficiency, as models must learn anatomical structures that could be specified in advance. Anatomical atlases provide a means to explicitly represent such shared spatial organization through registration to individual images \cite{Guimond2000Average, Dalca2019ConditionalTemplates}. This raises a fundamental question: can generative models leverage such anatomical references to simplify the learning problem and concentrate their capacity on patient-specific variations and fine-grained image details?

Anatomical atlases have long provided standardized references for understanding human anatomy and its variations \cite{Gray2015, Netter2022}. Recent generative approaches have incorporated anatomical priors through structural conditioning \cite{Li2026AnatomicalPriors}, learned templates \cite{Dalca2019ConditionalTemplates}, and deformation-based synthesis \cite{Starck2026DiffDef, Wang2025MorphLDM}. However, explicitly reformulating medical image generation around atlas-aligned residuals, rather than full images, remains largely unexplored. By registering an anatomical atlas to each image and subtracting it from the original volume, shared anatomical structure can be separated from patient-specific variation. We refer to the resulting geometric simplification as the \emph{Residual Manifold Hypothesis} (\cref{fig:1}).

In this work, we introduce \textbf{\themethod}, an \underline{A}tlas-\underline{A}nchored \underline{R}esidual \underline{D}iT framework that incorporates anatomical prior knowledge directly into both the generative objective and model architecture. Rather than generating full images directly, \themethod{} learns to generate atlas-relative residuals while maintaining anatomical context through persistent atlas conditioning and residual connections across network depth. Our contributions are summarized as follows:

\begin{enumerate}
    \item \textbf{Residual generative formulation.}
    We reformulate medical image generation as learning residuals relative to an anatomical atlas, focusing the generative objective on patient-specific variation.

    \item \textbf{Atlas-anchored residual transformer.}
    We introduce a diffusion transformer that integrates anatomical priors through spatial conditioning and residual connections across network depth.

    \item \textbf{Systematic empirical validation.}
    We evaluate our framework across six volumetric medical imaging datasets, demonstrating improvements in generative quality, convergence, and training efficiency.
\end{enumerate}

\begin{figure*}[!t]
    \centering
    \includegraphics[width=\linewidth]{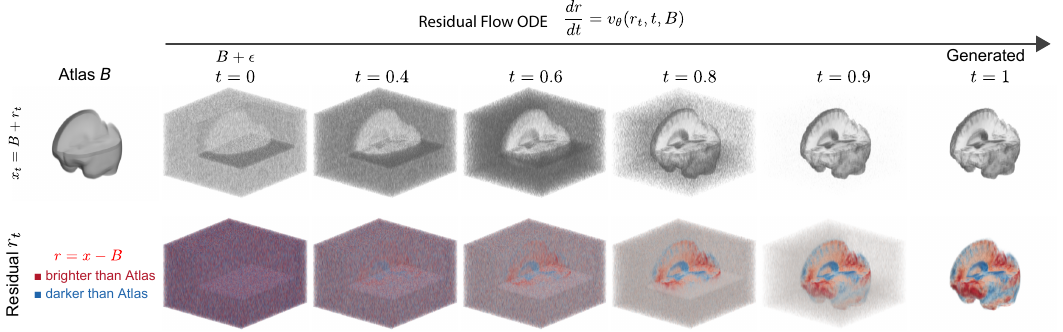}
    \caption{\textbf{3D volumetric generation with \themethod.}
    Inference-time sampling trajectory on BraTS MRI example, illustrating the
    progressive emergence of fine-grained anatomical structures through residual flow.
    The top row shows the generated volume $x_t = B + r_t$,
    while the bottom row visualizes the evolving residual $r_t$
    relative to the atlas. Red and blue indicate positive and negative
    deviations from the atlas, respectively.}
    \label{fig:3d-vis}
\end{figure*}

\section{Related Work}
\label{sec:related}

\subsection{Diffusion and Flow-Based Generative Models}
Diffusion and flow-based generative models transform noise into data through learned stochastic or deterministic processes~\cite{Song2021ScoreSDE,Ho2020DDPM,Song2021DDIM,Lipman2023FlowMatching,Liu2023RectifiedFlow}. DDPMs~\cite{Ho2020DDPM} learn to reverse a gradual noising process, while DDIMs~\cite{Song2021DDIM} introduce a faster deterministic sampling strategy. Score-based SDEs~\cite{Song2021ScoreSDE} extend diffusion to continuous time, allowing generation through either a reverse-time SDE or a corresponding deterministic probability-flow ODE. Flow matching~\cite{Lipman2023FlowMatching, Liu2023RectifiedFlow} instead directly regresses velocity fields along prescribed probability paths without solving an ODE during training. In practice, suitable flow paths can enable fast sampling while maintaining high generation quality~\cite{Lipman2023FlowMatching,Liu2023RectifiedFlow}, making flow matching an effective alternative to diffusion models.

These generative objectives can be used with different representations and architectures. Early diffusion models commonly use U-Net backbones~\cite{Ronneberger2015UNet} for pixel-space generation~\cite{Ho2020DDPM,Dhariwal2021Diffusion}. More recently, diffusion transformers~\cite{Peebles2023DiT,Esser2024RectifiedFlowTransformers} have demonstrated strong scalability with model capacity and computation. Independent of backbone choice, latent diffusion models~\cite{Rombach2022LDM} have become a common approach to high-resolution generation because compressed representations substantially reduce the computational demands of generative modeling. In volumetric medical imaging, 3D MedDiffusion \cite{wang2025meddiffusion} and MAISI \cite{Guo2025MAISI, zhao2025maisiv2} extend diffusion and flow-based synthesis to 3D MRI and CT.

\subsection{Anatomical Priors in Conditional Generation}

Conditional diffusion models incorporate external signals, such as text prompts and spatial cues, to guide image synthesis~\cite{Zhang2023ControlNet,Mou2024T2IAdapter}. In medical imaging, biological priors provide such guidance by specifying desired anatomical attributes and structures. These include regional brain volumes for 3D MRI generation~\cite{Pinaya2022BrainLDM}, segmentation-guided MRI and CT synthesis~\cite{Guo2025MAISI, zhao2025maisiv2, dorjsembe2024medddpm, konz2024segguideddiff}, modality-specific intensity priors for CT and MR synthesis~\cite{Yang2025Seg2Med}, and modified anatomical masks for counterfactual brain MRI generation~\cite{Li2026AnatomicalPriors}. Others combine anatomical structure with multimodal guidance, including text-guided CT synthesis with jointly modeled anatomical structures \cite{xu2024medsyn} and sketch- and text-conditioned 3D volume generation through intermediate segmentation masks \cite{an2026sketch2ct}. These demonstrate the effectiveness of incorporating anatomical knowledge into medical image generation.

\subsection{Population Atlases as Structural References}

Population atlases capture anatomical structures shared across subjects in a common spatial reference. By establishing a consistent coordinate system, atlases encode approximately invariant anatomical relationships, including relative orientation, scale, and spatial organization across aligned subjects~\cite{mazziotta2001probabilistic,fonov2011unbiased,collins1994automatic,Fonov2009MNI}. Such priors have been used to improve anatomical~\cite{Huang2021DeepAtlasPrior,Liang2020AtlasAware} and cancer segmentation~\cite{Li2025ProstAtlasDiff}. Beyond segmentation, deformable templates provide a reference for modeling subject-specific anatomical variation, with learning-based approaches jointly estimating population templates and the transformations aligning individual images~\cite{Dalca2019ConditionalTemplates}. 

More recently, diffusion models have generated deformation fields to synthesize individual brain MR images from learned templates~\cite{Wang2025MorphLDM} or construct condition-specific atlases from a population atlas~\cite{Starck2026DiffDef}. These approaches demonstrate how shared anatomical structure can be explicitly represented, leaving the generative model to capture variations relative to this reference. Building on the insight, we use a population atlas as the structural starting point for full-volume generation, allowing the model to focus on subject-specific intensity variations and fine-scale image details.
\section{Method}
\label{sec:method}

\definecolor{themethodred}{HTML}{2563eb} %
\definecolor{themethodblue}{HTML}{6e8cf0}
\definecolor{codeblue}{HTML}{15803d} %
\definecolor{codekw}{HTML}{a21caf} %

\lstdefinestyle{torchalgo}{
    language=Python,
    basicstyle=\ttfamily\scriptsize,
    columns=flexible,
    basewidth=0.5em,
    keepspaces=true,
    showstringspaces=false,
    commentstyle=\color{codeblue},
    keywordstyle=\color{codekw},
    moredelim=**[is][\color{themethodred}]{@!}{!@}
}

\begin{figure*}[t!]
\centering

\begin{minipage}[t]{0.48\textwidth}
\vspace{0pt}

\makeatletter
\expandafter\def\expandafter\lsthk@OnEmptyLine\expandafter{%
    \lsthk@OnEmptyLine \vspace{-1.38pt}%
}
\makeatother

\begin{algorithm}[H]
\caption{{\color{themethodred}\emph{\themethod{}}} training}
\label{alg:rdit_train}

\begin{lstlisting}[style=torchalgo,aboveskip=1pt,belowskip=1pt]
# x: training image; A: atlas
# R: affine atlas registration module

@!A = register_atlas(A, x)!@   # register atlas to image
@!r1 = x - A!@                 # compute residual target

t = sigmoid(randn())
eps = randn_like(x) 

@!rt!@ = (1 - t) * eps + t * @!r1!@
u = @!r1!@ - eps

u_pred = model(@!rt!@, t, @!A!@)
loss = mse_loss(u_pred, u)
\end{lstlisting}
\end{algorithm}
\end{minipage}%
\hfill
\begin{minipage}[t]{0.48\textwidth}
\vspace{0pt}
\makeatletter
\expandafter\def\expandafter\lsthk@OnEmptyLine\expandafter{%
    \lsthk@OnEmptyLine \vspace{-1.38pt}%
}
\makeatother
\begin{algorithm}[H]
\caption{{\color{themethodred}\emph{\themethod{}}} sampling (Euler)}
\label{alg:rdit_sample}
\begin{lstlisting}[style=torchalgo,aboveskip=1pt,belowskip=1pt]
# atlas: atlas; K: Euler steps
# pose: desired scan pose (e.g. axial, sagittal, random)

@!atlas = transform_atlas(atlas, pose)!@   # transform atlas to pose
@!r = randn_like(atlas)!@                  # initialize residual noise

for k in range(K):
    t = k / K
    u_pred = model(r, t, @!atlas!@)
    @!r!@ = @!r!@ + u_pred / K

@!x_pred = clamp(atlas + r, -1, 1)!@       # add final residual target
\end{lstlisting}\vspace{14.5pt}
\end{algorithm}
\end{minipage}
\end{figure*}

As shown in \cref{fig:2}, \themethod{} reformulates medical image generation by learning atlas-relative residuals directly in voxel space, rather than generating full images or relying on learned latent representations.

\subsection{Residual Flow Target}
\label{sec:residual_target}

Let $x$ denote a normalized single-channel volume and $A$ a population atlas. Rather than modeling the full image, we define the generation target as the residual between each volume and its individually registered atlas:
\begin{equation}
    r_1 = x - \mathcal{R}(A,x),
\end{equation}
where $\mathcal{R}(\cdot)$ denotes an instance-based affine registration operator of the atlas $A$ to the subject volume $x$. This subject-specific alignment accounts for variations in position and pose, allowing the residual to emphasize individual anatomical and appearance differences rather than shared anatomical structure. We model these residuals directly in volume space.

Following flow matching with linear conditional paths~\cite{Lipman2023FlowMatching,Liu2023RectifiedFlow}, we sample Gaussian noise $\epsilon \sim \mathcal{N}(0,I)$ and a flow time $t \in [0,1]$. We construct the interpolation
\begin{equation}
    r_t = (1-t)\epsilon + t r_1.
    \label{eq:residual_path}
\end{equation}
The corresponding target velocity is
\begin{equation}
    u = \frac{\mathrm{d}r_t}{\mathrm{d}t}
      = r_1-\epsilon = x-\mathcal{R}(A,x)-\epsilon.
\end{equation}
Thus, in image coordinates, the interpolation starts from the atlas-plus-noise state rather than pure Gaussian noise.

Our network $v_\theta(r_t,t,A)$ predicts this velocity conditioned on the current residual state, flow time, and atlas. The residual flow-matching objective is
\begin{equation}
    \mathcal{L}_{\mathrm{RFM}}
    =
    \mathbb{E}_{x,A,\epsilon,t}
    \left[
    \left\|
    v_\theta(r_t,t,\mathcal{R}(A,x)) - (r_1-\epsilon)
    \right\|_2^2
    \right].
    \label{eq:rfm}
\end{equation}
Given the generated terminal residual $\hat r_1$, we reconstruct the image by adding back the atlas:
\begin{equation}
    \hat{x}=\operatorname{clip}(\mathcal{R}(A,x)+\hat r_1,-1,1).
    \label{eq:residual_reconstruction}
\end{equation}
This additive reconstruction provides a direct path from the atlas to the output while the generative model learns the subject-specific correction.

\subsection{Atlas-Anchored Transformer}
\label{sec:atlas_transformer}

Inspired by DiT~\cite{Peebles2023DiT}, we introduce an atlas-anchored transformer for predicting the residual velocity field. The network separately embeds the noisy residual and atlas, updates an atlas-initialized token state, and retains the original atlas tokens as a reference throughout subsequent blocks.

\paragraph{Input embeddings.}
The residual state $r_t$ and atlas $A$ are divided into non-overlapping cubic patches of side length $p$. Separate learned projections $P_r$ and $P_A$ map each patch to $d$ features. We add a shared learned positional embedding $E\in\mathbb{R}^{N\times d}$ and apply separate layer normalizations:
\begin{equation}
    \begin{aligned}
        Y   &= \operatorname{LN}_r\bigl(P_r(r_t)+E\bigr),\\
        A_0 &= \operatorname{LN}_A\bigl(P_A(A)+E\bigr).
    \end{aligned}
\end{equation}
Here, $Y$ contains the noisy-residual tokens and $A_0$ the atlas tokens, both of shape $N\times d$, where $N=DHW/p^3$. For volumes of size $32\times64\times64$ and patch size $4^3$, each stream contains $2{,}048$ tokens. The atlas tokens $A_0$ initialize the evolving state and serve as the reference for subsequent atlas-anchored blocks.

\paragraph{Atlas-anchored blocks.}
Let $A_\ell$ denote the evolving token state entering block $\ell$, for $\ell=0,\ldots,L-1$. The first block combines the atlas tokens with the noisy residual, while subsequent blocks combine the evolving state with the original atlas tokens:
\begin{equation}
    H_\ell =
    \begin{cases}
        F_0\bigl([A_0, Y]\bigr), & \ell=0,\\
        F_\ell\bigl([A_\ell, A_0]\bigr), & 1\leq\ell<L.
    \end{cases}
\end{equation}
Here, $[\cdot, \cdot]$ denotes feature concatenation at corresponding spatial positions, and each $F_\ell:\mathbb{R}^{2d}\rightarrow\mathbb{R}^{d}$ is a learned affine projection. The noisy residual is therefore injected directly only at the first block, while every later block receives the evolving state together with the original atlas representation.

Each block computes a time-conditioned update from $H_\ell$. Let $c$ denote a sinusoidal time embedding transformed by a learned MLP. The attention and feed-forward operations are
\begin{equation}
    \begin{aligned}
        U_\ell &= H_\ell + g_\ell^{\mathrm{attn}}(c)\odot
        \operatorname{MHA}_\ell\!\left(
        M_\ell^{\mathrm{attn}}(H_\ell,c)\right),\\
        \Delta_\ell &= g_\ell^{\mathrm{ff}}(c)\odot
        \operatorname{MLP}_\ell\!\left(
        M_\ell^{\mathrm{ff}}(U_\ell,c)\right).
    \end{aligned}
\end{equation}
Here, $\operatorname{MHA}_\ell$ denotes multi-head self-attention, each $M_\ell$ applies layer normalization followed by a time-dependent scale and shift, and each $g_\ell$ is a featurewise gate. The resulting update is added to the evolving state:
\begin{equation}
    A_{\ell+1}=A_\ell+\frac{\Delta_\ell}{\sqrt{L}}.
\label{eq:additive_residual}
\end{equation}
The attention residual acts within the working tokens, while the feed-forward branch provides the update to $A_\ell$.

After $L$ blocks, a time-conditioned velocity head projects $A_L$ to $p^3$ voxelwise velocities per token. These are unpatchified to obtain the volumetric velocity field $v_\theta(r_t,t,A)$. The original atlas tokens $A_0$ remain unchanged across blocks within each network evaluation, while their embedding parameters are learned end-to-end.

\subsection{Atlas Residual Connections}

Atlas residual connections provide an explicit identity pathway
for anatomical information and gradient propagation across
network depth. Unrolling the $L$ transformer blocks from \cref{eq:additive_residual} yields

\begin{equation}
A_L
=
A_0
+
\frac{1}{\sqrt{L}}
\sum_{\ell=0}^{L-1}\Delta_\ell.
\label{eq:atlas_residual_unroll}
\end{equation}

Thus, the final representation $A_L$ retains an explicit additive
path from the original atlas embedding $A_0$, with learned
transformations contributing residual corrections.

To examine gradient propagation, let
$g_L = \nabla_{A_L}\mathcal{L}_{\mathrm{RFM}}$
denote the gradient of the residual flow-matching objective
with respect to the final hidden state.
Differentiating \cref{eq:atlas_residual_unroll}
with respect to $A_0$ gives

\begin{equation}
\begin{aligned}
\nabla_{A_0}\mathcal{L}_{\mathrm{RFM}}
&=
\left(
I + \frac{1}{\sqrt{L}}
\sum_{\ell=0}^{L-1}J_\ell
\right)^\top g_L \\
&=
g_L
+
\frac{1}{\sqrt{L}}
\sum_{\ell=0}^{L-1}J_\ell^\top g_L,
\end{aligned}
\label{eq:atlas_gradient}
\end{equation}

where $J_\ell = \mathrm{d}\Delta_\ell/\mathrm{d}A_0$
is the total Jacobian of each residual update with respect
to the original atlas embedding, including dependencies
through intermediate states and repeated atlas conditioning. \cref{eq:atlas_gradient} separates gradient
propagation into an identity component and contributions
through learned residual transformations. The identity
pathway allows gradients to reach the atlas representation
without traversing a product of learned layer Jacobians.
Furthermore, explicitly reintroducing $A_0$ at each
transformer block maintains direct access to the anatomical
reference throughout network depth.

In contrast, conventional atlas-conditioned transformers
fuse the atlas and noisy input into an initial representation,
requiring atlas information to propagate through subsequent
learned transformations. Although standard transformer
residual connections preserve identity pathways for their
hidden states (``inner'' connection), they do not provide an independent identity
pathway from the original atlas embedding (``outer'' connection). Our architecture
therefore combines persistent anatomical conditioning with
atlas-anchored gradient propagation, reducing reliance on
learned transformations to preserve the structural prior.

\subsection{Training and Sampling}
\label{sec:training_sampling}

\paragraph{Training.}
As shown in \cref{alg:rdit_train}, for each training pair $(x,A)$, we sample Gaussian noise
$\epsilon\sim\mathcal{N}(0,I)$ and a flow time
$t=\operatorname{sigmoid}(s)$, where $s\sim\mathcal{N}(0,1)$.
We construct the interpolated residual using
\cref{eq:residual_path} and optimize the velocity-matching
objective in \cref{eq:rfm}. Training requires only
direct velocity prediction, without integrating the flow.

We apply atlas-token dropout with probability $0.05$ per
training sample. For a selected sample, the entire normalized
atlas token array $A_0$ is zeroed before state initialization
and block fusion. The atlas volume $A$ used to construct the
residual target remains unchanged. We also zero-initialize
the gate-producing projections and the final velocity
projection. Atlas token dropout is disabled at inference.

\paragraph{Sampling.}
\Cref{fig:3d-vis} visualizes the evolution of the generated residual and reconstructed volume during sampling. As in \cref{alg:rdit_sample}, 
given an aligned atlas $A$, generation starts from
$r(0)\sim\mathcal{N}(0,I)$ and integrates the learned
velocity field:
\begin{equation}
    \frac{\mathrm{d}r(t)}{\mathrm{d}t}
    =v_\theta(r(t),t,A),\qquad t\in[0,1].
\end{equation}
We use $K=200$ explicit Euler steps, with
$t_k=k/K$ and $r^{(0)}=r(0)$:
\begin{equation}
    r^{(k+1)}=r^{(k)}
    +\frac{1}{K}v_\theta(r^{(k)},t_k,A),
    \qquad k=0,\ldots,K-1.
\end{equation}
At each step, the network evaluates the current residual
state using the same atlas, without carrying hidden token
states between solver steps. The terminal residual
$\hat r_1=r^{(K)}$ is then added to the atlas to reconstruct
the image using \cref{eq:residual_reconstruction}.

\begin{figure}[h]
    \includegraphics[width=\linewidth]{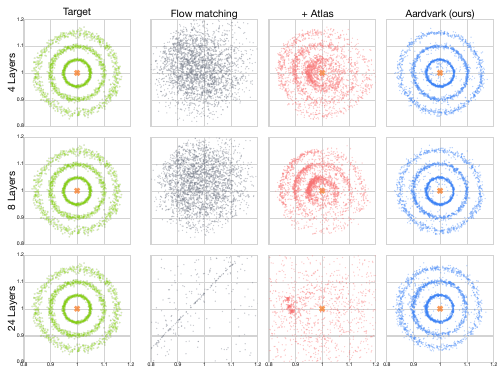}
    \caption{
    \textbf{Synthetic evaluation of the Residual Manifold Hypothesis.}
    Comparison of generated samples from three concentric rings embedded in $\mathbb{R}^{16}$ and projected to 2D for visualization. Rows correspond to MLP depths of 4, 8, and 24. Orange crosses indicate the shared center (atlas analogue).
    }
    \label{fig:synthetic_2d}
\end{figure}

\begin{figure*}[!ht]
    \centering
    \includegraphics[width=\linewidth]{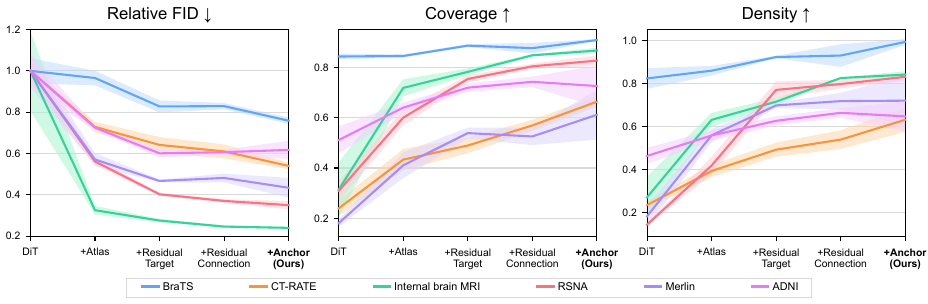}
\caption{
\textbf{Progressive improvements through atlas anchoring and residualization.}
Generative performance across six datasets at $64^2$ resolution evaluated over three training seeds. Lower FID and higher coverage and density are better. Reproducible improvement in generative metrics is observed across datasets.
}
    \label{fig:ablation-ladder}
\end{figure*}

\subsection{Synthetic Experiment}
\label{sec:synthetic}

We design a controlled geometric experiment using three off-center concentric circles to investigate whether prior structural knowledge simplifies generative learning. The data construction captures two aspects of our atlas-based framework: radius normalization aligns observations to a common reference geometry, analogous to anatomical registration, while subtracting the shared center mimics atlas residualization. Observations are embedded as $x=P(A+s(u+\eta))\in\mathbb{R}^{16}$, where $P$ is a fixed random orthonormal embedding matrix, $A$ is the shared center (atlas), $u$ is sampled uniformly from the unit circle, $s$ selects one of three radii with equal probability, and $\eta$ is independent isotropic Gaussian noise. Residualization yields $r=(x-PA)/s$, mapping all three rings to a common noisy unit circle. Generated samples are projected back to 2D using $P^\top$ for visualization.

We compare three flow-matching variants: standard \emph{flow matching} generates $x$ directly, while \emph{conditioning only} additionally receives the embedded center $PA$ and radius $s$. In contrast, \emph{\themethod{}} generates $r$ with the same conditioning and residual connections across hidden layers. All variants use width-256 MLPs with 4, 8, or 24 linear layers and the same flow-matching objective. As in \cref{fig:synthetic_2d}, standard flow matching fails to recover the concentric rings at all depths. Conditioning partially recovers the structure at 4 and 8 layers, but produces greater spread and less distinct separation, with the improvement disappearing at 24 layers. In contrast, \themethod{} consistently recovers the underlying geometry and ring separation across all depths. By removing translation and scale, residualization maps the observations to a shared residual distribution, supporting our hypothesis.

\section{Experiments}
\label{sec:exp-res}

\subsection{Datasets}
\label{sec:dataset}

We evaluate on six volumetric datasets spanning different modalities and anatomies: ADNI brain MRI~\cite{Jack2010ADNIMRI} (5,159 T1-weighted volumes from 1,745 participants), BraTS-GLI brain MRI~\cite{BraTS} (1,251 cases), an internal clinical brain MRI cohort (9,504 volumes), RSNA-IHD head CT~\cite{RSNA} (25,272 examinations), CT-RATE chest CT~\cite{CTRATE} (20,000 scans), and Merlin abdominal CT~\cite{Merlin} (20,439 scans). Our clinical brain MRI cohort was collected with Institutional Review Board approval and waived informed consent (IRB\# HUM00229133). MRI intensities are normalized per volume, using 99.5th-percentile scaling for ADNI and BraTS. CT intensities are clipped to $[0,80]$ HU for RSNA-IHD,  $[-1150, 350]$ HU for CT-RATE, and $[-160,240]$ HU for Merlin, followed by linear normalization.

\subsection{Implementation Details}
\label{sec:implem}

\noindent\textbf{Model configurations and baselines.}
\themethod{} adopts volumetric DiT architectures with 3D patch embeddings and full self-attention over volumetric tokens without an autoencoder. For \cref{tab:main_results}, we additionally implement a latent-space flow-matching baseline, denoted as Latent flow matching, using a pretrained continuous VAE from~\cite{zhao2025maisiv2} and a DiT-S backbone. It is trained from scratch on the same in-domain datasets as \themethod{} to isolate the effects of training data and encoder pretraining from the methodological gains.

\noindent\textbf{Optimization.}
All of our models use AdamW \cite{loshchilov2019adamw} (learning rate $10^{-4}$, effective batch size 64, weight decay 0.01) and EMA (decay 0.999). At $64^2$, models are trained for 100k steps with 2k warmup and cosine decay. For $256^2$ generation, we adopt coarse-to-fine training \cite{berrada2024improved}: 100k steps of $64^2$ pretraining followed by 200k steps of $256^2$ fine-tuning. Further details are provided in the Supplementary Material.

\noindent\textbf{Atlases.} Each atlas is initialized as the voxel-wise mean of its training volumes and refined over five iterative rounds in which every volume is affinely registered to the current atlas by maximizing normalized cross-correlation and the registered volumes are re-averaged~\cite{Guimond2000Average}. We compare different atlas construction strategies in \cref{sec:experiments-atlasselect}.

\subsection{Evaluation}
\label{sec:eval}

We evaluate generative quality using Fr\'echet Inception Distance (FID) \cite{Heusel2017FID}, density, and coverage \cite{Naeem2020DensityCoverage}, computed on mid-axial range 2D slices with ImageNet-pretrained Inception-v3 features \cite{szegedy2016inception}. Each evaluation compares 1,000 generated volumes against 1,000 held-out real volumes. Results at $64^2$ are averaged over three independent training seeds, and results at $256^2$, including \cref{tab:main_results}, over three bootstrap resamples. Additional implementation details, evaluation protocols, and baseline configurations are provided in the Supplementary Material.

\begin{table*}[!t]
\centering
\caption{\textbf{Main results across six imaging datasets.}
Results are evaluated on mid-axial range 2D slices at $256^2$ resolution.
Best available results are highlighted in \textbf{bold}.
Lower FID and higher coverage and density are better.
-- indicates unavailable results.}
\label{tab:main_results}
\setlength{\tabcolsep}{3pt}
\renewcommand{\arraystretch}{1.15}
\resizebox{\textwidth}{!}{%
\begin{tabular}{@{}l*{18}{c}@{}}
\toprule

& \multicolumn{9}{c}{\textbf{MRI}}
& \multicolumn{9}{c}{\textbf{CT}} \\
\cmidrule(lr){2-10}
\cmidrule(l){11-19}

& \multicolumn{3}{c}{\textbf{BraTS}}
& \multicolumn{3}{c}{\textbf{Internal Brain MRI}}
& \multicolumn{3}{c}{\textbf{ADNI}}
& \multicolumn{3}{c}{\textbf{RSNA}}
& \multicolumn{3}{c}{\textbf{CT-RATE}}
& \multicolumn{3}{c}{\textbf{Merlin}} \\

\cmidrule(lr){2-4}
\cmidrule(lr){5-7}
\cmidrule(lr){8-10}
\cmidrule(lr){11-13}
\cmidrule(lr){14-16}
\cmidrule(l){17-19}

\textbf{Method}
& FID$\downarrow$ & Cov.$\uparrow$ & Den.$\uparrow$
& FID$\downarrow$ & Cov.$\uparrow$ & Den.$\uparrow$
& FID$\downarrow$ & Cov.$\uparrow$ & Den.$\uparrow$
& FID$\downarrow$ & Cov.$\uparrow$ & Den.$\uparrow$
& FID$\downarrow$ & Cov.$\uparrow$ & Den.$\uparrow$
& FID$\downarrow$ & Cov.$\uparrow$ & Den.$\uparrow$ \\
\midrule

3D MedDiffusion \cite{wang2025meddiffusion}
& $98.14$ & $0.30$ & $0.39$
& $170.16$ & $0.05$ & $0.06$
& $187.44$ & $0.00$ & $0.00$
& $201.41$ & $0.02$ & $0.03$
& $182.30$ & $0.00$ & $0.01$
& $86.38$ & $0.16$ & $0.14$ \\

NV-Generate-CTMR \cite{zhao2025maisiv2}
& $75.76$ & $0.62$ & $0.56$
& $91.69$ & $0.40$ & $0.43$
& $145.75$ & $0.01$ & $0.01$
& -- & -- & --
& $68.21$ & $0.33$ & $0.28$
& $134.86$ & $0.07$ & $0.08$ \\

GPT-image-2.5-Flare \cite{openai2026images25}
& $103.42$ & $0.19$ & $0.13$
& $114.86$ & $0.29$ & $0.35$
& $123.52$ & $0.04$ & $0.04$
& $147.62$ & $0.09$ & $0.15$
& $97.11$ & $0.09$ & $0.04$
& $75.18$ & $\mathbf{0.27}$ & $\mathbf{0.29}$ \\

Latent flow matching \cite{Peebles2023DiT, Lipman2023FlowMatching}
& $83.00$ & $0.24$ & $0.21$
& $105.42$ & $0.17$ & $0.22$
& $128.95$ & $0.00$ & $0.02$
& $122.00$ & $0.05$ & $0.04$
& $76.73$ & $0.09$ & $0.04$
& $147.19$ & $0.01$ & $0.01$ \\

\textbf{\themethod{} (Ours)}
& $\mathbf{58.49}$ & $\mathbf{0.66}$ & $\mathbf{0.61}$
& $\mathbf{55.37}$ & $\mathbf{0.54}$ & $\mathbf{0.68}$
& $\mathbf{43.31}$ & $\mathbf{0.37}$ & $\mathbf{0.19}$
& $\mathbf{46.43}$ & $\mathbf{0.63}$ & $\mathbf{0.70}$
& $\mathbf{43.91}$ & $\mathbf{0.48}$ & $\mathbf{0.36}$
& $\mathbf{71.02}$ & $0.22$ & $0.13$ \\

\bottomrule
\end{tabular}
}
\end{table*}
\begin{figure*}[!t]
    \centering
    \includegraphics[width=\linewidth]{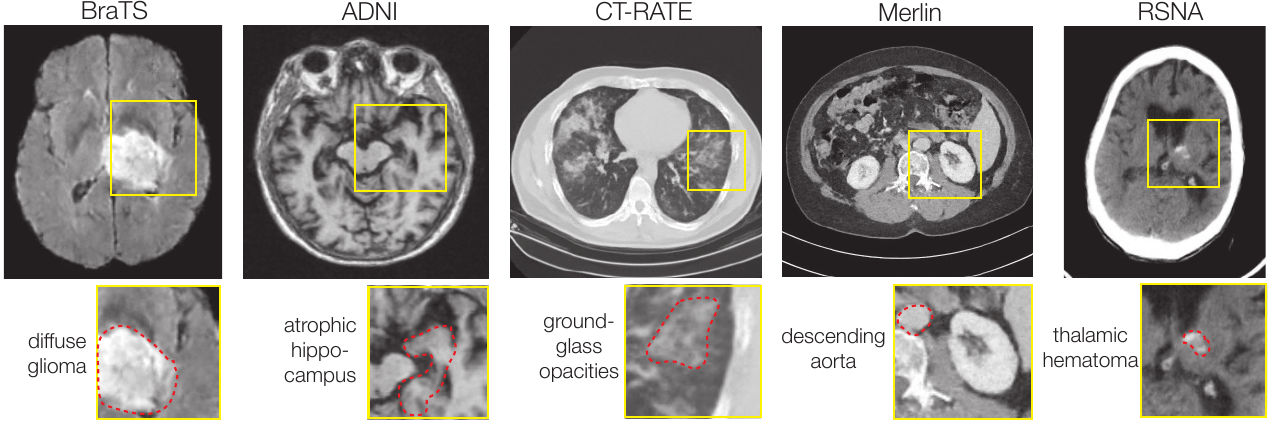}
    \caption{\textbf{\themethod{} generation across diverse medical imaging datasets.}
Zoomed-in regions highlight fine-grained anatomical and pathological details,
demonstrating the fidelity and generalizability of our approach. More examples are in the Supplementary Material.}
    \label{fig:high_res_visualization}
\end{figure*}
\section{Results}
\label{sec:results}

\subsection{Architectural contributions}
\themethod{} improves upon the baseline DiT through modules introduced in \cref{sec:method}:
\begin{itemize}[label=+]
    \item \textbf{Atlas:} Conditions generation on a registered atlas.
    \item \textbf{Residual target:} Predicts the residual target.
    \item \textbf{Residual connection:} Includes residual connection around the Residualized DiT block.
    \item \textbf{Anchor:} Injects the atlas into every DiT block.
\end{itemize}
To assess their contributions, we progressively add components to a baseline DiT across six datasets. 
\Cref{fig:ablation-ladder} reports the average FID, Coverage, and Density, with full per-seed results in Supplementary Material.

\subsection{Main Results}
\label{sec:results-main}

As shown in \cref{tab:main_results}, \themethod{} achieves the lowest FID across all six datasets and the highest coverage and density on five of them (on Merlin, GPT-image-2.5-Flare attains higher coverage and density), demonstrating consistent improvements in generative quality across imaging modalities and anatomical regions. Qualitative examples in \cref{fig:high_res_visualization} illustrate generated anatomical and pathological details.

\subsection{Scaling}
\label{sec:results-scaling}
\begin{figure}[!ht]
    \centering
    \includegraphics[width=\linewidth]{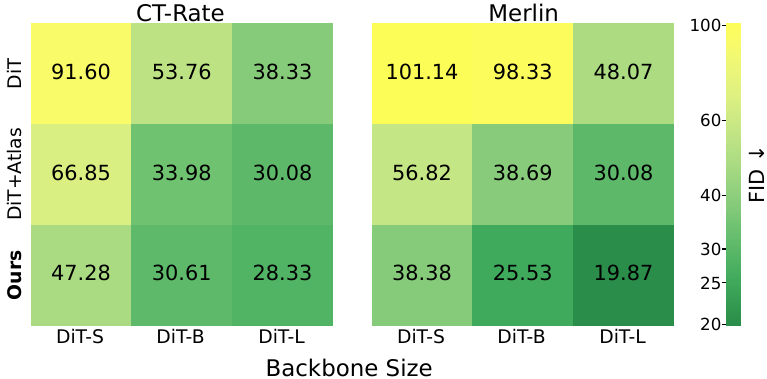}
    \caption{\textbf{Backbone Scaling.}
FID across DiT-S/B/L on CT-RATE and Merlin.
\themethod{} achieves the lowest FID at every model scale on both datasets.}
    \label{fig:scaling_fid}
\end{figure}

We use DiT-S for efficiency and evaluate DiT-B and DiT-L to study model scaling. As shown in \cref{fig:scaling_fid} and Supplementary Material, larger backbones lower FID for all methods on CT-RATE and Merlin, where \themethod{} achieves the lowest FID at every model scale, demonstrating gains complementary to model scaling. On Internal Brain MRI, \themethod{} achieves FID comparable to DiT+Atlas at DiT-B and DiT-L while maintaining higher coverage and density.

\subsection{Training Efficiency and Convergence}
\label{sec:results-training-efficiency}

\begin{figure}[!t]
    \centering
    \includegraphics[width=.85\linewidth]{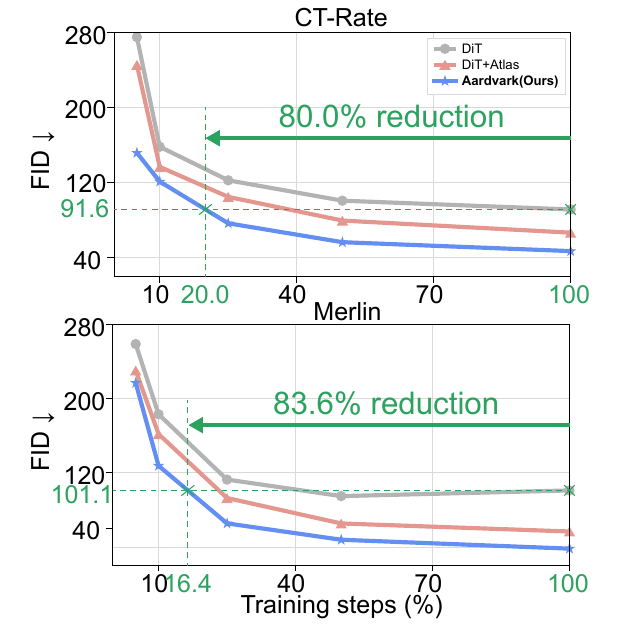}
    \caption{\textbf{Training Efficiency and Convergence.}
    FID across CT-RATE and Merlin with three model configurations. \themethod{} achieves comparable generative quality with fewer training steps.}
    \label{fig:training_efficiency}
\end{figure}

We evaluate training efficiency by tracking FID across datasets. As shown in \cref{fig:training_efficiency} and Supplementary Material, \themethod{} matches the FID of the fully trained DiT using only 20.0\% and 16.4\% of the training steps on CT-RATE and Merlin, respectively, and 29.2\% on the pre-registered BraTS dataset, demonstrating faster convergence through atlas conditioning and residual modeling.

\subsection{Image Resolution and Token Count}
\label{sec:results-resolution}

\begin{figure}[!t]
    \centering
    \includegraphics[width=\linewidth]{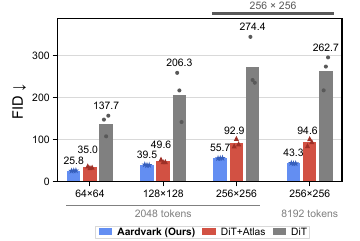}
    \caption{\textbf{Image Resolution and Token Count.}
    FID across three image resolutions on the Internal Brain MRI dataset, with additional token scaling at $256^2$. Our method consistently outperforms the baseline, exhibiting less degradation at higher resolutions and further improvements with increased token count.}
    \label{fig:img_resolution_fid-only}
\end{figure}

We investigate how image resolution affects the benefits of residualization by evaluating generation at $64^2$, $128^2$, and $256^2$ resolutions in voxel space. At $256^2$, we additionally increase the token count from 2,048 to 8,192 to examine the effect of finer tokenization. As resolution increases, modeling fine-grained anatomical details becomes more challenging, particularly when generating full images directly from noise. As shown in \cref{fig:img_resolution_fid-only} and Supplementary Material, \themethod{} maintains robust generative performance as resolution increases, whereas baseline FID increases substantially. Increasing the token count to 8,192 further reduces FID for \themethod{}, while providing little benefit to the baselines.

\subsection{Atlas Selection}
\label{sec:experiments-atlasselect}

To evaluate the influence of atlas selection, we hold the model architecture, training data, and optimization fixed while varying the atlas used for conditioning and residual generation. We compare our default iterative affine atlas from our internal brain MRI dataset with three independently constructed brain atlases (MNI \cite{Fonov2009MNI}, ADNI \cite{Jack2010ADNIMRI}, and BraTS \cite{BraTS}), a Gaussian-smoothed atlas ($\sigma=6$ voxels), and a binarized head mask that preserves gross shape and pose but removes internal anatomical detail.

\begin{table}[!t]
\centering
\small
\caption{\textbf{Ablation of atlas construction methods.} Anatomically informative atlases achieve comparable generative quality.}
\label{tab:atlasselect}
\begin{tabular}{lccc}
\toprule
Atlas & FID $\downarrow$ & Coverage $\uparrow$ & Density $\uparrow$ \\
\midrule
Iterative (ours, default) & \textbf{25.30} & \textbf{0.879} & 0.841 \\
ADNI \cite{Jack2010ADNIMRI}                      & 26.83 & 0.865 & \textbf{0.865} \\
Smoothed ($\sigma{=}6$)    & 26.87 & 0.848 & 0.804 \\
BraTS \cite{BraTS}                     & 29.00 & 0.830 & 0.824 \\
MNI \cite{Fonov2009MNI}                       & 29.98 & 0.843 & 0.779 \\
\midrule
Binarized (no anatomy)     & 51.44 & 0.563 & 0.594 \\
\midrule
No atlas     & 119.07 & 0.263 & 0.232 \\
\bottomrule
\end{tabular}
\end{table}

As shown in \cref{tab:atlasselect}, anatomically informative atlases achieve comparable generative quality (FID 25.30--29.98), despite differences in source populations and construction methods. Even a binarized atlas retaining only coarse spatial structure substantially outperforms the no-atlas baseline (FID 51.44 vs. 119.07). These results suggest that coarse spatial guidance already facilitates generation, while anatomical structure provides additional information that further simplifies residual learning.
\subsection{Limitations and Future Directions}
\label{sec:limitations}

Several directions remain for extending \themethod{} beyond its current scope. First, our framework uses a single population atlas per dataset with image-specific registration. Using multiple population-specific atlases could further improve the representation of anatomical variation associated with aging and disease. Second, atlases are constructed independently of generative training, whereas joint optimization of atlas representations and generative models could further improve anatomical modeling. Finally, the modular atlas-anchored architecture could be extended to incorporate multimodal conditioning, such as clinical reports or pathology masks, enabling controllable generation of specific anatomical and pathological features.

\section{Conclusion}
\label{sec:conclusion}
We introduce \textbf{\themethod}, an atlas-anchored residual generation framework that constructively separates shared anatomical structure from patient-specific variation to simplify the generative problem. Across six volumetric medical imaging datasets, \themethod{} improves generative quality and training efficiency, supporting the hypothesis that anatomical priors simplify generative learning. Our findings suggest a general principle for generative learning that incorporating what is already known allows models to focus their learning capacity on the residual variation.

\section*{Acknowledgments}
We would like to thank Karen Eddy (University of Michigan), Gary Laderach (University of Michigan), Brock Palen (University of Michigan) and Muhammad Bhalli (University of Michigan) for providing technical support. David Hanauer (University of Michigan) for support with the University of Michigan Electronic Medical Record Search Engine (EMERSE). Anthony Rosenzweig (University of Michigan) for scientific guidance.

This work was supported by the following National Institutes of Health (NIH) funding sources: K12NS080223 (T.C.H.). This work was supported by the Chan Zuckerberg Initiative (CZI), Frankel Institute for Heart and Brain Health (T.C.H.), the Mark Trauner Brain Research Fund, the Zenkel Family Foundation (T.C.H.), Ian’s Friends Foundation (T.C.H.) and the UM Precision Health Investigators Awards grant program (T.C.H.). The funders had no role in study design, data collection and analysis, decision to publish or preparation of the manuscript.

This research was also supported, in part, through computational resources and services provided by Advanced Research Computing, a division of Information and Technology Services at the University of Michigan.

\section*{LLM Usage Statement}

ChatGPT and Codex (OpenAI) were used to assist with manuscript writing, related work preparation, code generation, experimental design and analysis, figure preparation, and reviewer-style feedback. The authors directed, supervised, and reviewed all AI-assisted work and take full responsibility for the submitted content.
{
\small
\bibliographystyle{ieeenat_fullname}
\bibliography{main}
}
\clearpage
\onecolumn
\begin{center}
  {\Large\bfseries \thetitle\par}
  \vspace{0.5em}
  {\large Supplementary Material\par}
  \vspace{1em}
\end{center}
\appendix

\setcounter{section}{0}
\setcounter{figure}{0}
\setcounter{table}{0}
\setcounter{equation}{0}

\renewcommand{\thesection}{S\arabic{section}}
\renewcommand{\thefigure}{S\arabic{figure}}
\renewcommand{\thetable}{S\arabic{table}}
\renewcommand{\theequation}{S\arabic{equation}}

\newcommand{\ablbase}[1]{\makebox[3.6em][r]{$#1$}\hspace{0.3em}\makebox[3.7em][l]{}}
\newcommand{\ablcell}[2]{\makebox[3.6em][r]{$#1$}\hspace{0.3em}\makebox[3.7em][l]{{\scriptsize #2}}}

\section{Implementation and evaluation}
\label{sec:supp_implementation}
\Cref{tab:supp_protocol} and \Cref{tab:supp_baselines} provide the training and evaluation protocols and baseline configurations, respectively. We additionally detail the metric computation procedure below.
\begin{table}[H]
\centering
\caption{\textbf{Training and evaluation protocol.} Optimization schedules, resolution-specific training procedures, and evaluation settings used in our experiments. Unless otherwise specified, settings are shared across the corresponding model comparisons.}
\label{tab:supp_protocol}
\begin{tabularx}{\textwidth}{@{}lX@{}}
\toprule
Setting & Configuration \\
\midrule
Optimizer & AdamW; learning rate $10^{-4}$; weight decay 0.01; effective batch size 64 \\
EMA & Decay 0.999 \\
$64^2$ training & 100k steps; 2k warmup steps; cosine decay \\
$256^2$ training & 100k steps at $64^2$, followed by 200k fine-tuning steps at $256^2$ \\
Architecture & Volumetric DiT in voxel space; 3D patch embeddings; full self-attention \\
Evaluation & 1,000 generated and 1,000 held-out real volumes; three independent training seeds for $64^2$ and three bootstrap resamples for $256^2$; central 50\% of axial slices; FID (ImageNet-pretrained Inception-v3), density, coverage \\
CT windowing & CT intensities are clipped to $[0,80]$ HU for RSNA-IHD,  $[-1150, 350]$ HU for CT-RATE, and $[-160,240]$ HU for Merlin, followed by linear normalization \\
\bottomrule
\end{tabularx}
\end{table}
\begin{table}[H]
\centering
\caption{\textbf{Baseline configurations.} Model architectures, pretrained components, and sampling settings for the comparison methods. The GPT-based synthetic slice generation pipeline is described in \cref{sec:supp_synthetic}.}
\label{tab:supp_baselines}
\begin{tabularx}{\textwidth}{@{}lX@{}}
\toprule
Baseline & Configuration\\
\midrule
DiT/ DiT+Atlas & Volumetric DiT with flow matching; architectural differences illustrated in \cref{fig:overview_arch} \\
Latent flow matching & Pretrained MAISI-v2 \cite{zhao2025maisiv2} encoder and an in-domain DiT-S flow model trained from scratch. The aggregate improvements reported in the abstract are computed relative to this baseline, using metrics averaged across the six datasets \\
3D MedDiffusion \cite{wang2025meddiffusion}& Pretrained $4\times$ PatchVolume autoencoder and BiFlowNet; DDIM with 200 steps. $48^3$ latent grids for MRI and $64^3$ for CT. Each generated volume has a recorded seed and conditioning class \\
NV-Generate-CTMR \cite{zhao2025maisiv2}& Pretrained MAISI-v2 rectified-flow models: \texttt{rflow-mr-brain} for MRI and \texttt{rflow-ct} for CT; 200 inference steps; $256\times256\times128$ output dimensions\\
GPT synthetic slices &  Two-stage prompting pipeline and per-dataset specifications in \cref{sec:supp_synthetic} \\
\bottomrule
\end{tabularx}
\end{table}

\paragraph{Metrics computation protocol.}
Slices are stratified by modality within the middle 50\% of volume depth with slice-selection seed 42. Native slices are resized directly to $299\times299$ by bilinear interpolation (\texttt{align\_corners=False}). Grayscale slices are repeated across three channels, quantized to uint8 and divided by 255, then normalized by ImageNet means and standard deviations. Inference uses FP32 and metric statistics use FP64; coverage and density use $k=5$.

\paragraph{High-resolution training and tokenization.} We adopt a coarse-to-fine training strategy \cite{berrada2024improved} for high-resolution volumetric generation. We use a patch size of 4 and apply spatial token merging to control the computational cost of volumetric self-attention. Learned positional embeddings are interpolated to match the target token grid during resolution transfer. Model weights and optimizer states are carried over from the pretrained checkpoint.
\clearpage

\section{Architectural ablations}
\begin{figure}[H]
    \centering
    \includegraphics[width=\linewidth]{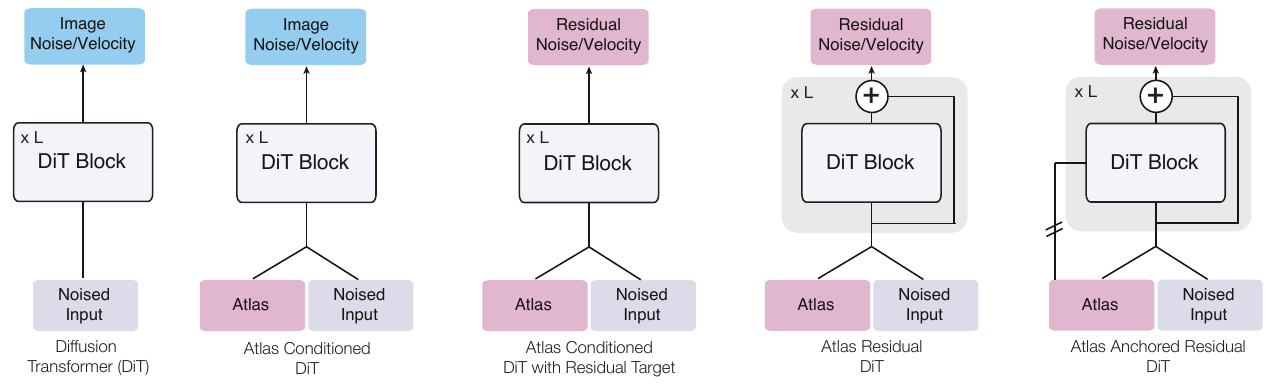}
    \caption{\textbf{Cumulative architectural configurations.} Five progressively enhanced configurations: baseline DiT, atlas conditioning, residual prediction, outer residual connections, and persistent atlas anchoring (\themethod, ours). Each configuration retains the components introduced in the preceding stages.}
    \label{fig:overview_arch}
\end{figure}

We evaluate five configurations to examine the contributions of atlas conditioning, residual targets, residual connections, and atlas anchoring (\cref{fig:overview_arch}). The baseline DiT models the full image from a noisy input. The second adds atlas conditioning while retaining the full-image target. The third instead models the residual relative to the registered atlas, separating shared anatomical structure from subject-specific variation. The fourth adds the outer residual connection around the residualized DiT block. The last one (\themethod, ours) adds atlas anchoring, reintroducing the atlas embedding at every block to maintain access to the anatomical reference throughout network depth. Each configuration retains the components introduced in the preceding configurations. \Cref{tab:ablation_rungs1} summarizes the mean metrics across six datasets, while \cref{tab:ablation_rungs} provides the corresponding per-seed results. 

\begin{table}[H]
\centering
\caption{\textbf{Cumulative architectural ablation results.} Mean FID ($\downarrow$), Coverage ($\uparrow$), and Density ($\uparrow$) across six datasets at $64^2$ resolution over three training seeds. Best results are \textbf{bolded}. Arrows indicate change relative to the preceding configuration.}
\label{tab:ablation_rungs1}
\setlength{\tabcolsep}{3pt}
\renewcommand{\arraystretch}{1.12}
\scriptsize

\resizebox{\textwidth}{!}{%
\begin{tabular}{@{}l*{6}{c}@{}}
\toprule
& \multicolumn{3}{c}{\textbf{MRI}}
& \multicolumn{3}{c}{\textbf{CT}} \\
\cmidrule(lr){2-4}
\cmidrule(l){5-7}

& \textbf{BraTS}
& \textbf{Internal Brain MRI}
& \textbf{ADNI}
& \textbf{RSNA}
& \textbf{CT-RATE}
& \textbf{Merlin} \\
\midrule

\emph{FID ($\downarrow$)}\\
Baseline DiT
& \ablbase{32.28}
& \ablbase{107.63}
& \ablbase{34.11}
& \ablbase{69.31}
& \ablbase{80.67}
& \ablbase{98.19} \\

+Atlas
& \ablcell{31.17}{\textcolor{green!60!black}{$\downarrow1.11$}}
& \ablcell{35.04}{\textcolor{green!60!black}{$\downarrow72.59$}}
& \ablcell{24.73}{\textcolor{green!60!black}{$\downarrow9.38$}}
& \ablcell{38.92}{\textcolor{green!60!black}{$\downarrow30.39$}}
& \ablcell{58.80}{\textcolor{green!60!black}{$\downarrow21.87$}}
& \ablcell{56.08}{\textcolor{green!60!black}{$\downarrow42.11$}} \\

+Residual target
& \ablcell{26.72}{\textcolor{green!60!black}{$\downarrow4.44$}}
& \ablcell{29.66}{\textcolor{green!60!black}{$\downarrow5.38$}}
& \ablcell{\mathbf{20.49}}{\textcolor{green!60!black}{$\downarrow4.23$}}
& \ablcell{27.90}{\textcolor{green!60!black}{$\downarrow11.02$}}
& \ablcell{51.77}{\textcolor{green!60!black}{$\downarrow7.03$}}
& \ablcell{45.87}{\textcolor{green!60!black}{$\downarrow10.21$}} \\

+Residual connection
& \ablcell{26.77}{\textcolor[HTML]{991b1b}{$\uparrow0.05$}}
& \ablcell{26.51}{\textcolor{green!60!black}{$\downarrow3.15$}}
& \ablcell{20.69}{\textcolor[HTML]{991b1b}{$\uparrow0.20$}}
& \ablcell{25.68}{\textcolor{green!60!black}{$\downarrow2.23$}}
& \ablcell{49.21}{\textcolor{green!60!black}{$\downarrow2.55$}}
& \ablcell{47.30}{\textcolor[HTML]{991b1b}{$\uparrow1.43$}} \\

=\textbf{\themethod{}(ours)}
& \ablcell{\mathbf{24.50}}{\textcolor{green!60!black}{$\downarrow2.28$}}
& \ablcell{\mathbf{25.85}}{\textcolor{green!60!black}{$\downarrow0.66$}}
& \ablcell{21.06}{\textcolor[HTML]{991b1b}{$\uparrow0.37$}}
& \ablcell{\mathbf{24.26}}{\textcolor{green!60!black}{$\downarrow1.42$}}
& \ablcell{\mathbf{43.57}}{\textcolor{green!60!black}{$\downarrow5.64$}}
& \ablcell{\mathbf{42.63}}{\textcolor{green!60!black}{$\downarrow4.67$}} \\

\midrule
\emph{Coverage ($\uparrow$)}\\
Baseline DiT
& \ablbase{0.843}
& \ablbase{0.314}
& \ablbase{0.511}
& \ablbase{0.309}
& \ablbase{0.239}
& \ablbase{0.181} \\

+Atlas
& \ablcell{0.846}{\textcolor{green!60!black}{$\uparrow0.003$}}
& \ablcell{0.719}{\textcolor{green!60!black}{$\uparrow0.405$}}
& \ablcell{0.640}{\textcolor{green!60!black}{$\uparrow0.129$}}
& \ablcell{0.600}{\textcolor{green!60!black}{$\uparrow0.291$}}
& \ablcell{0.433}{\textcolor{green!60!black}{$\uparrow0.194$}}
& \ablcell{0.411}{\textcolor{green!60!black}{$\uparrow0.230$}} \\

+Residual target
& \ablcell{0.887}{\textcolor{green!60!black}{$\uparrow0.041$}}
& \ablcell{0.782}{\textcolor{green!60!black}{$\uparrow0.063$}}
& \ablcell{0.719}{\textcolor{green!60!black}{$\uparrow0.079$}}
& \ablcell{0.754}{\textcolor{green!60!black}{$\uparrow0.154$}}
& \ablcell{0.489}{\textcolor{green!60!black}{$\uparrow0.056$}}
& \ablcell{0.539}{\textcolor{green!60!black}{$\uparrow0.128$}} \\

+Residual connection
& \ablcell{0.877}{\textcolor[HTML]{991b1b}{$\downarrow0.010$}}
& \ablcell{0.848}{\textcolor{green!60!black}{$\uparrow0.066$}}
& \ablcell{\mathbf{0.743}}{\textcolor{green!60!black}{$\uparrow0.024$}}
& \ablcell{0.804}{\textcolor{green!60!black}{$\uparrow0.050$}}
& \ablcell{0.569}{\textcolor{green!60!black}{$\uparrow0.080$}}
& \ablcell{0.525}{\textcolor[HTML]{991b1b}{$\downarrow0.014$}} \\

=\textbf{\themethod{}(ours)}
& \ablcell{\mathbf{0.909}}{\textcolor{green!60!black}{$\uparrow0.032$}}
& \ablcell{\mathbf{0.867}}{\textcolor{green!60!black}{$\uparrow0.019$}}
& \ablcell{0.726}{\textcolor[HTML]{991b1b}{$\downarrow0.017$}}
& \ablcell{\mathbf{0.827}}{\textcolor{green!60!black}{$\uparrow0.023$}}
& \ablcell{\mathbf{0.664}}{\textcolor{green!60!black}{$\uparrow0.095$}}
& \ablcell{\mathbf{0.612}}{\textcolor{green!60!black}{$\uparrow0.087$}} \\

\midrule
\emph{Density ($\uparrow$)}\\
Baseline DiT
& \ablbase{0.825}
& \ablbase{0.271}
& \ablbase{0.464}
& \ablbase{0.143}
& \ablbase{0.235}
& \ablbase{0.182} \\

+Atlas
& \ablcell{0.861}{\textcolor{green!60!black}{$\uparrow0.036$}}
& \ablcell{0.632}{\textcolor{green!60!black}{$\uparrow0.361$}}
& \ablcell{0.559}{\textcolor{green!60!black}{$\uparrow0.095$}}
& \ablcell{0.419}{\textcolor{green!60!black}{$\uparrow0.276$}}
& \ablcell{0.393}{\textcolor{green!60!black}{$\uparrow0.158$}}
& \ablcell{0.559}{\textcolor{green!60!black}{$\uparrow0.377$}} \\

+Residual target
& \ablcell{0.924}{\textcolor{green!60!black}{$\uparrow0.063$}}
& \ablcell{0.716}{\textcolor{green!60!black}{$\uparrow0.084$}}
& \ablcell{0.627}{\textcolor{green!60!black}{$\uparrow0.068$}}
& \ablcell{0.771}{\textcolor{green!60!black}{$\uparrow0.352$}}
& \ablcell{0.493}{\textcolor{green!60!black}{$\uparrow0.100$}}
& \ablcell{0.699}{\textcolor{green!60!black}{$\uparrow0.140$}} \\

+Residual connection
& \ablcell{0.931}{\textcolor{green!60!black}{$\uparrow0.007$}}
& \ablcell{0.826}{\textcolor{green!60!black}{$\uparrow0.110$}}
& \ablcell{\mathbf{0.664}}{\textcolor{green!60!black}{$\uparrow0.037$}}
& \ablcell{0.798}{\textcolor{green!60!black}{$\uparrow0.027$}}
& \ablcell{0.539}{\textcolor{green!60!black}{$\uparrow0.046$}}
& \ablcell{0.719}{\textcolor{green!60!black}{$\uparrow0.020$}} \\

=\textbf{\themethod{}(ours)}
& \ablcell{\mathbf{0.995}}{\textcolor{green!60!black}{$\uparrow0.064$}}
& \ablcell{\mathbf{0.842}}{\textcolor{green!60!black}{$\uparrow0.016$}}
& \ablcell{0.648}{\textcolor[HTML]{991b1b}{$\downarrow0.016$}}
& \ablcell{\mathbf{0.832}}{\textcolor{green!60!black}{$\uparrow0.034$}}
& \ablcell{\mathbf{0.632}}{\textcolor{green!60!black}{$\uparrow0.093$}}
& \ablcell{\mathbf{0.721}}{\textcolor{green!60!black}{$\uparrow0.002$}} \\
\bottomrule
\end{tabular}}%

\end{table}
\clearpage

\begin{table}[H]
\centering
\caption{\textbf{Per-seed architectural ablation results.} 
Best and second-best results within each dataset and seed are \textbf{bold} and \underline{underlined}, respectively.
}
\label{tab:ablation_rungs}
\footnotesize
\setlength{\tabcolsep}{3pt}
\renewcommand{\arraystretch}{1.05}
\begin{tabular}{@{}lc rrr@{\hspace{9pt}}rrr@{\hspace{9pt}}rrr@{}}
\toprule
 & & \multicolumn{3}{c}{\textbf{BraTS}} & \multicolumn{3}{c}{\textbf{Internal Brain MRI}} & \multicolumn{3}{c}{\textbf{ADNI Brain MRI}} \\
\cmidrule(lr){3-5}\cmidrule(lr){6-8}\cmidrule(l){9-11}
\textbf{Method} & \textbf{Seed} & FID $\downarrow$ & Cov. $\uparrow$ & Den. $\uparrow$ & FID $\downarrow$ & Cov. $\uparrow$ & Den. $\uparrow$ & FID $\downarrow$ & Cov. $\uparrow$ & Den. $\uparrow$ \\
\midrule
Baseline DiT & 0 & 31.39 & 0.832 & 0.835 & 119.07 & 0.263 & 0.232 & 30.87 & 0.570 & 0.501 \\
 & 1 & 30.91 & 0.855 & 0.866 & 83.71 & 0.439 & 0.381 & 36.19 & 0.465 & 0.426 \\
 & 2 & 34.53 & 0.843 & 0.772 & 120.09 & 0.240 & 0.200 & 35.26 & 0.499 & 0.464 \\
+Atlas & 0 & 30.36 & 0.845 & 0.840 & 37.56 & 0.684 & 0.602 & 24.81 & 0.663 & 0.588 \\
 & 1 & 30.67 & 0.840 & 0.884 & 33.22 & 0.720 & 0.627 & 24.37 & 0.625 & 0.543 \\
 & 2 & 32.48 & 0.852 & 0.858 & 34.33 & 0.752 & 0.666 & 25.00 & 0.632 & 0.545 \\
+Residual target & 0 & \underline{26.89} & \underline{0.880} & \underline{0.918} & 30.12 & 0.793 & 0.713 & \textbf{20.08} & \underline{0.737} & 0.640 \\
 & 1 & \underline{25.72} & 0.890 & 0.925 & 28.69 & 0.787 & 0.735 & 21.29 & 0.704 & 0.603 \\
 & 2 & 27.56 & \underline{0.890} & \underline{0.930} & 30.16 & 0.767 & 0.701 & \textbf{20.12} & \underline{0.717} & \underline{0.638} \\
+Residual connection & 0 & 27.34 & 0.855 & 0.888 & \underline{27.15} & \underline{0.852} & \underline{0.824} & 21.16 & \textbf{0.767} & \textbf{0.688} \\
 & 1 & 26.53 & \underline{0.897} & \underline{0.990} & \underline{26.49} & \underline{0.849} & \textbf{0.829} & \underline{20.53} & \underline{0.734} & \underline{0.661} \\
 & 2 & \underline{26.45} & 0.878 & 0.915 & \textbf{25.90} & \underline{0.844} & \underline{0.826} & \underline{20.38} & \textbf{0.727} & \textbf{0.644} \\
=\textbf{\themethod{}(ours)} & 0 & \textbf{24.85} & \textbf{0.908} & \textbf{0.981} & \textbf{25.30} & \textbf{0.879} & \textbf{0.841} & \underline{20.42} & 0.731 & \underline{0.656} \\
 & 1 & \textbf{23.95} & \textbf{0.905} & \textbf{1.008} & \textbf{26.02} & \textbf{0.865} & \underline{0.827} & \textbf{19.99} & \textbf{0.805} & \textbf{0.713} \\
 & 2 & \textbf{24.69} & \textbf{0.913} & \textbf{0.995} & \underline{26.22} & \textbf{0.858} & \textbf{0.859} & 22.77 & 0.643 & 0.574 \\
\bottomrule
\\
\toprule
 & & \multicolumn{3}{c}{\textbf{RSNA Head CT}} & \multicolumn{3}{c}{\textbf{CT-RATE}} & \multicolumn{3}{c}{\textbf{Merlin}} \\
\cmidrule(lr){3-5}\cmidrule(lr){6-8}\cmidrule(l){9-11}
\textbf{Method} & \textbf{Seed} & FID $\downarrow$ & Cov. $\uparrow$ & Den. $\uparrow$ & FID $\downarrow$ & Cov. $\uparrow$ & Den. $\uparrow$ & FID $\downarrow$ & Cov. $\uparrow$ & Den. $\uparrow$ \\
\midrule
Baseline DiT & 0 & 65.28 & 0.346 & 0.150 & 78.74 & 0.228 & 0.222 & 90.10 & 0.190 & 0.229 \\
 & 1 & 73.06 & 0.266 & 0.136 & 81.96 & 0.216 & 0.226 & 99.18 & 0.188 & 0.187 \\
 & 2 & 69.58 & 0.314 & 0.143 & 81.31 & 0.274 & 0.256 & 105.29 & 0.164 & 0.131 \\
+Atlas & 0 & 38.25 & 0.628 & 0.461 & 59.33 & 0.406 & 0.401 & 52.53 & 0.469 & 0.591 \\
 & 1 & 38.22 & 0.606 & 0.416 & 56.58 & 0.482 & 0.417 & 57.89 & 0.389 & 0.532 \\
 & 2 & 40.30 & 0.567 & 0.378 & 60.48 & 0.412 & 0.362 & 57.82 & 0.374 & 0.555 \\
+Residual target & 0 & 27.73 & 0.740 & 0.766 & 54.30 & 0.454 & 0.507 & \textbf{45.97} & \textbf{0.563} & \textbf{0.706} \\
 & 1 & 27.53 & 0.770 & \underline{0.812} & 52.69 & 0.512 & 0.455 & \underline{45.14} & 0.522 & 0.706 \\
 & 2 & 28.44 & 0.752 & 0.735 & 48.32 & 0.502 & 0.516 & 46.49 & 0.531 & 0.684 \\
+Residual connection & 0 & \underline{25.29} & \underline{0.801} & \underline{0.786} & \underline{49.46} & \underline{0.586} & \underline{0.540} & 49.45 & 0.488 & \underline{0.680} \\
 & 1 & \underline{25.40} & \underline{0.816} & 0.787 & \underline{51.82} & \underline{0.544} & \underline{0.496} & 47.20 & \underline{0.532} & \underline{0.721} \\
 & 2 & \underline{26.33} & \underline{0.796} & \underline{0.822} & \underline{46.36} & \underline{0.578} & \textbf{0.583} & \underline{45.26} & \underline{0.556} & \textbf{0.756} \\
=\textbf{\themethod{}(ours)} & 0 & \textbf{25.08} & \textbf{0.805} & \textbf{0.813} & \textbf{43.36} & \textbf{0.684} & \textbf{0.641} & \underline{47.80} & \underline{0.501} & 0.594 \\
 & 1 & \textbf{25.02} & \textbf{0.830} & \textbf{0.833} & \textbf{42.40} & \textbf{0.666} & \textbf{0.683} & \textbf{38.62} & \textbf{0.691} & \textbf{0.821} \\
 & 2 & \textbf{22.67} & \textbf{0.846} & \textbf{0.849} & \textbf{44.95} & \textbf{0.642} & \underline{0.572} & \textbf{41.48} & \textbf{0.643} & \underline{0.748} \\
\bottomrule
\end{tabular}
\end{table}

The contribution of atlas conditioning varies across datasets, with FID reductions
ranging from 3.4\% to 67.4\%. On BraTS, where volumes are already registered to a common anatomical
reference, atlas conditioning alone reduces FID by only 3.4\% (32.28 to 31.17), as expected given the
pre-existing spatial alignment. Nevertheless, introducing the residual target provides a further
14.3\% reduction, and the full \themethod{} configuration reduces FID by 21.4\% relative to atlas conditioning alone.
In contrast, our internal clinical brain MRI dataset contains substantial variation in acquisition pose
and anatomical alignment. Atlas conditioning alone reduces FID by 67.4\% (107.63 to 35.04), demonstrating
the benefit of providing an explicit anatomical reference. Introducing the residual target further
reduces FID to 29.66, while the full \themethod{} configuration achieves an FID of 25.85, corresponding
to an additional 26.2\% reduction over atlas conditioning alone.

Despite the substantial variation in the effectiveness of atlas conditioning, introducing the residual target
consistently improves FID across all six datasets, with reductions ranging from 12.0\% to 28.3\%.
These results suggest that residual generation provides benefits beyond spatial alignment and
anatomical conditioning alone, consistent with the convergence behavior discussed in \cref{sec:suppl_effi-conv}.

\clearpage

\section{Scaling, convergence, and resolution}
\subsection{Backbone scaling}
We evaluate the effect of backbone scaling on CT-RATE, Merlin, and Internal Brain MRI using DiT-S, DiT-B, and DiT-L at $64 \times 64$ in-plane resolution (\Cref{tab:supp_scaling_metrics}). 
 On CT-RATE and Merlin, \themethod{} achieves the lowest FID across all three backbone sizes, indicating that the benefits of residualization persist as model capacity increases. On Internal Brain MRI, \themethod{} achieves comparable FID to DiT+Atlas at larger backbone sizes while maintaining higher coverage and density, suggesting that the benefits of residualization may depend on both dataset characteristics and model capacity.

\begin{table}[H]
\centering
\caption{\textbf{Full backbone scaling results.} FID $\downarrow$; coverage (Cov.) and density (Den.) $\uparrow$ across three methods, three backbone sizes, and three datasets. Bold values indicate the best result within each dataset, backbone, and metric.}

\label{tab:supp_scaling_metrics}
\footnotesize
\setlength{\tabcolsep}{3pt}
\renewcommand{\arraystretch}{1.12}
\begin{tabular}{@{}ll rrr@{\hspace{9pt}}rrr@{\hspace{9pt}}rrr@{}}
\toprule
 & & \multicolumn{3}{c}{\textbf{CT-RATE}} & \multicolumn{3}{c}{\textbf{Merlin}} & \multicolumn{3}{c}{\textbf{Internal Brain MRI}} \\
\cmidrule(lr){3-5}\cmidrule(lr){6-8}\cmidrule(l){9-11}
\textbf{Method} & \textbf{Backbone} & FID $\downarrow$ & Cov. $\uparrow$ & Den. $\uparrow$ & FID $\downarrow$ & Cov. $\uparrow$ & Den. $\uparrow$ & FID $\downarrow$ & Cov. $\uparrow$ & Den. $\uparrow$ \\
\midrule
DiT & DiT-S & 91.60 & 0.228 & 0.222 & 101.14 & 0.190 & 0.229 & 107.63 & 0.314 & 0.271 \\
 & DiT-B & 53.76 & 0.686 & 0.431 & 98.33 & 0.464 & 0.433 & 23.53 & 0.910 & 0.890 \\
 & DiT-L & 38.33 & 0.806 & 0.562 & 48.07 & 0.668 & 0.646 & 25.38 & 0.895 & 1.034 \\
\midrule%
DiT+Atlas & DiT-S & 66.85 & 0.482 & 0.417 & 56.82 & 0.469 & 0.591 & 29.53 & 0.719 & 0.631\\
 & DiT-B & 33.98 & 0.814 & 0.609 & 38.69 & 0.754 & 0.842 & \textbf{17.34} & 0.953 & 1.128 \\
 & DiT-L & 30.08 & 0.880 & 0.701 & 30.11 & 0.823 & 0.808 & \textbf{23.62} & 0.924 & 1.037 \\
\midrule%
\textbf{\themethod{}(ours)} & DiT-S & \textbf{47.28} & \textbf{0.666} & \textbf{0.683} & \textbf{38.38} & \textbf{0.691} & \textbf{0.821} & \textbf{21.84} & 0.867 & 0.842\\
 & DiT-B & \textbf{30.61} & \textbf{0.900} & \textbf{0.806} & \textbf{25.53} & \textbf{0.881} & \textbf{0.985} & 17.41 & \textbf{0.957} & \textbf{1.193} \\
 & DiT-L & \textbf{28.33} & \textbf{0.896} & \textbf{0.730} & \textbf{19.87} & \textbf{0.916} & \textbf{1.028} & 24.00 & \textbf{0.932} & \textbf{1.085} \\
\bottomrule
\end{tabular}
\end{table}

\subsection{Training efficiency and convergence}
\label{sec:suppl_effi-conv}
\begin{figure}[H]
\centering
\includegraphics[width=\linewidth]{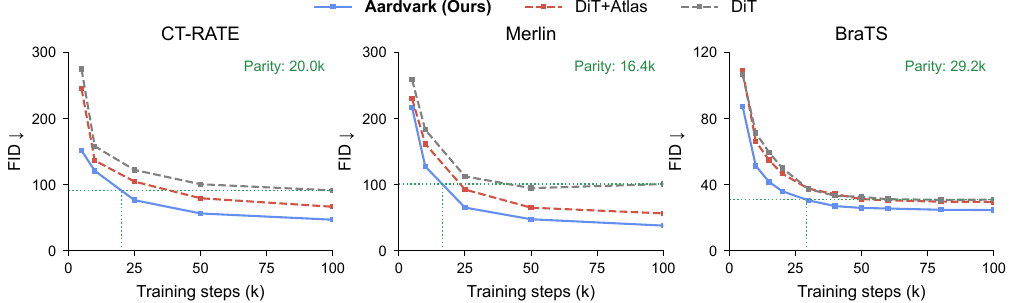}
\caption{\textbf{Training-efficiency curves.} FID ($\downarrow$) over 100k training steps for DiT, DiT+Atlas, and \themethod{} (ours) on CT-RATE, Merlin, and BraTS at $64 \times 64$ in-plane resolution. Horizontal dotted lines indicate the final FID of DiT, while vertical dotted lines mark the interpolated training step at which \themethod{} reaches the same FID. \themethod{} converges substantially faster on CT-RATE and Merlin, with smaller but persistent gains on the pre-registered BraTS dataset.}
\label{fig:supp_convergence}
\end{figure}

We compare the convergence behavior of DiT, DiT+Atlas, and \themethod{} on CT-RATE, Merlin, and BraTS at $64 \times 64$ in-plane resolution (\Cref{fig:supp_convergence}). \themethod{} reaches the final FID of the baseline DiT after only 20.0k and 16.4k steps on CT-RATE and Merlin, respectively, corresponding to 20.0\% and 16.4\% of the baseline training budget. The convergence curves on BraTS are closer, particularly between DiT and DiT+Atlas. This is expected because BraTS volumes are spatially pre-registered to a common anatomical reference. Still, \themethod{} reaches the baseline FID after approximately 29.2k training steps, suggesting that reformulating generation in residual space provides benefits beyond supplying the atlas as a conditioning signal.

\subsection{Image resolution and token count}
\begin{figure}[H]
    \centering
    \includegraphics[width=\linewidth]{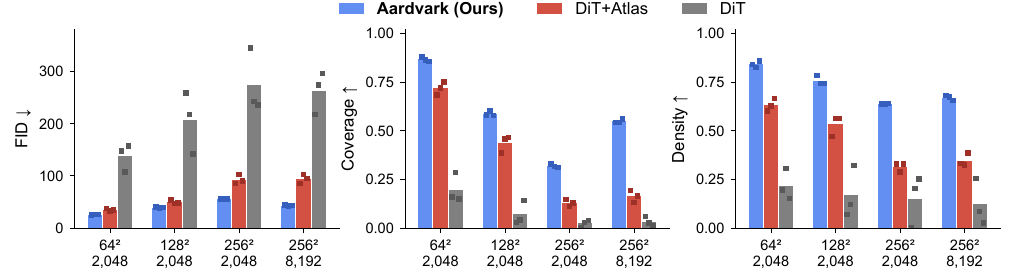}
    \caption{\textbf{Image resolution and token count.} Axial FID ($\downarrow$), Coverage ($\uparrow$), and Density ($\uparrow$) for DiT, DiT+Atlas, and \themethod{} (ours) on Internal Brain MRI at $64 \times 64$, $128 \times 128$, and $256 \times 256$ in-plane resolutions. The first three settings use 2,048 tokens, while the additional $256 \times 256$ configuration uses 8,192 tokens. Bars indicate mean values and markers indicate individual measurements.}
    \label{fig:img_resolution}
\end{figure}

\Cref{fig:img_resolution} extends the resolution and token-count analysis in \cref{fig:img_resolution_fid-only} of the main paper by reporting FID, coverage, and density on Internal Brain MRI. As in the main-paper comparison, increasing in-plane resolution substantially increases FID for the baseline DiT, whereas \themethod{} exhibits a smaller degradation. \themethod{} also maintains higher coverage and density across all evaluated resolutions. At $256 \times 256$, increasing the token count from 2,048 to 8,192 further improves \themethod{}'s FID and coverage, with comparatively limited gains for the baselines. These results suggest that residualization facilitates high-resolution voxel-space generation and remains complementary to finer tokenization.

\clearpage
\section{Qualitative examples}
\subsection{Visualizing \themethod{} generations}
\begin{figure}[H]
\centering
 \includegraphics[width=\linewidth]{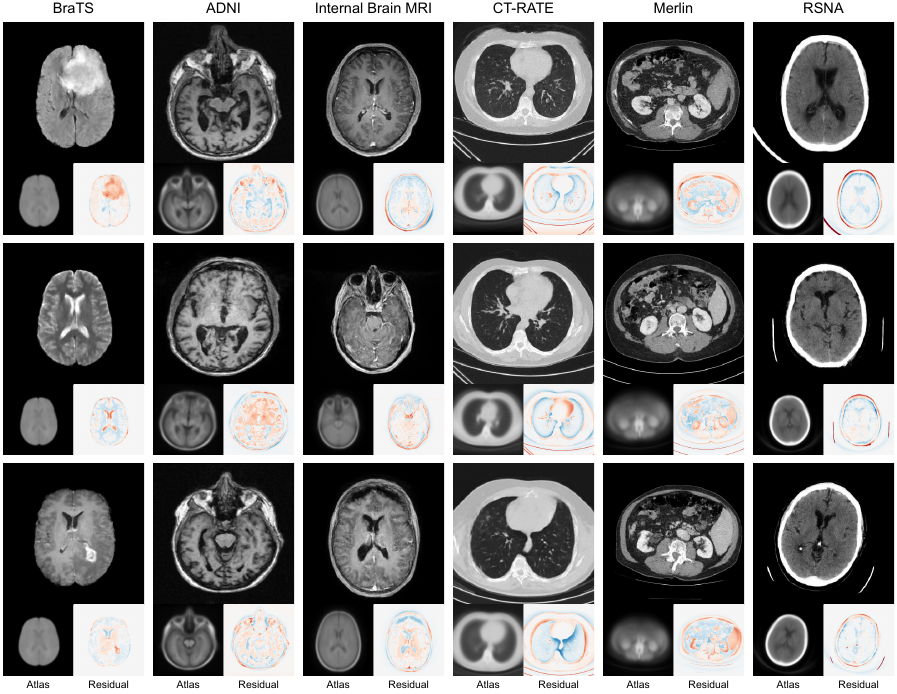}
\caption{\textbf{Additional generation examples.} Three
generated axial slices from each of six MRI and CT datasets
at $256 \times 256$ resolution. Beneath each slice,
two half-width panels show the corresponding conditioning
atlas (left) and signed residual, computed as the generated
slice minus the atlas (right). Generated slices and atlases retain their
saved intensity mapping, without additional contrast
adjustment, sharpening, or smoothing.}
\label{fig:supp_examples}
\end{figure}

\Cref{fig:supp_examples}  visualizes the decomposition of generated images into their conditioning atlases and atlas-relative residuals across six datasets at $256 \times 256$ in-plane resolution. The atlases provide coarse anatomical structure, while the residuals capture subject-specific intensity variations and finer anatomical details. Across both MRI and CT, the generated images combine the shared anatomical reference with spatially varying residual details.

\clearpage
\subsection{Comparison with benchmark methods}
\label{sec:supp_qualitative_comparison}
\begin{figure}[H]
\centering
\includegraphics[width=\linewidth]{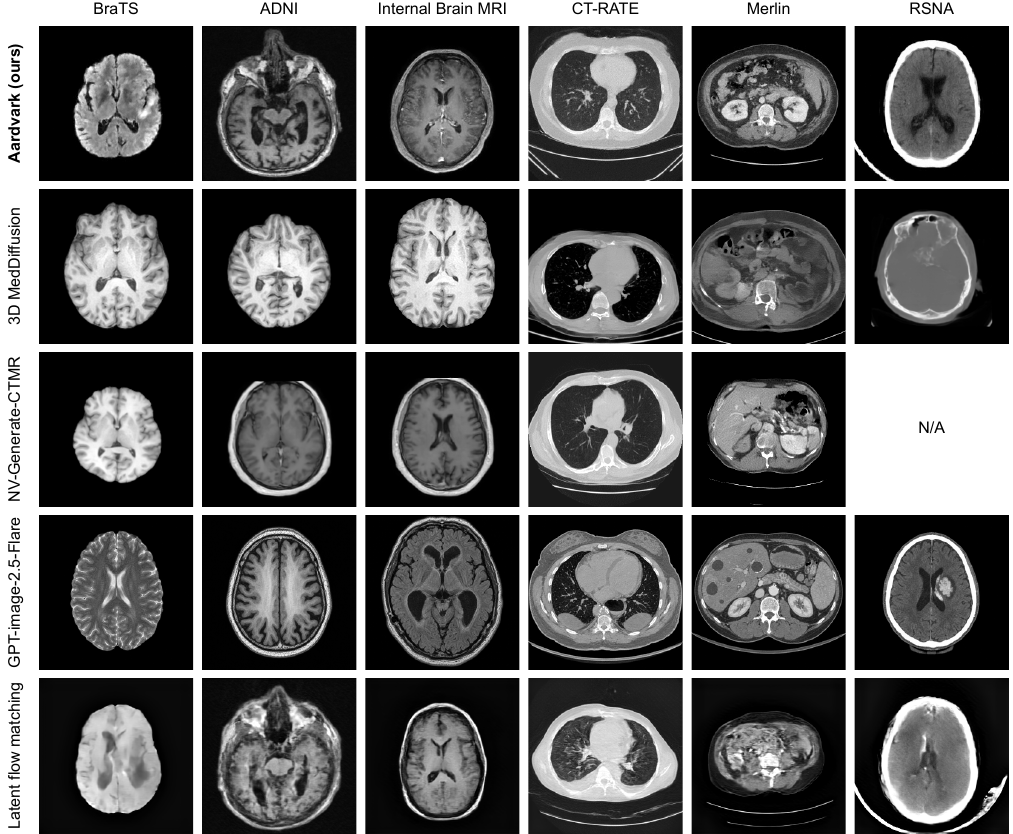}
\caption{\textbf{Qualitative comparison across six datasets.} 
Representative generated axial slices from five methods at $256 \times 256$ resolution. For Internal Brain MRI, we use the available 3D MedDiffusion brain MRI checkpoint, which was trained on skull-stripped images, whereas our dataset retains the skull. NV-Generate-CTMR results for RSNA are unavailable because no brain CT checkpoint was released. 3D MedDiffusion struggles with lack of diversity in brain MRI generation and overly coarse anatomical details in chest and abdominal imaging. NV-Generate-CTMR is the strongest clinical baseline model, but lags behind Aardvark in generative metrics across all datasets. GPT-image-2.5-Flare generates high-detail images, but they are clinically and anatomically inaccurate. Inaccurate brain ventricles, basal ganglia anatomy, liver cysts, and intracranial hemorrhage patterns reflect incomplete modeling of human anatomy and pathology.}
\label{fig:supp_method_comparison}
\end{figure}

\Cref{fig:supp_method_comparison} compares representative generated axial slices across six datasets, complementing the quantitative results in \cref{tab:main_results}. The examples illustrate differences in anatomical structure, tissue contrast, and image texture across methods. All samples are independently generated and are not matched by subject or anatomical level.

\clearpage
\section{Generative objectives and atlas registration}
\subsection{Generality across generative methods}

Although our main results use flow matching for its simplicity and efficiency, the proposed residual formulation is also compatible with diffusion-based generation. To examine the applicability of residualization beyond flow matching, we compare diffusion and flow-matching objectives under a matched 50k-step training budget on Internal Brain MRI (\cref{tab:diff_fm}) using \themethod.

\begin{table}[H]
\centering
\caption{\textbf{Comparison of generative objectives.}  FID ($\downarrow$), Coverage ($\uparrow$), and Density ($\uparrow$) for diffusion and flow matching on Internal Brain MRI at $64 \times 64$ in-plane resolution. These results compare performance at a fixed training budget rather than fully converged performance. }
\label{tab:diff_fm}
\begin{tabular}{lccc}
\toprule
 & FID $\downarrow$ & Coverage $\uparrow$ & Density $\uparrow$ \\
\midrule
Diffusion      & 37.82 & 0.669 & 0.688 \\
Flow matching  & \textbf{23.43} & \textbf{0.900} & \textbf{0.892} \\
\bottomrule
\end{tabular}
\end{table}

\subsection{Atlas registration}
\label{sec:abl-register}
We examine sensitivity to atlas registration using the rotation perturbation ranges reported in \cref{tab:atlas_registration}. The table includes image-quality and pose-fidelity measurements; SO(3) denotes the rotation perturbations. These BraTS-GLI experiments hold the target-pose distribution fixed while corrupting the conditioning atlas. For each generated volume $x$, let $a_{\rm true}$ denote the atlas warped to the target rotation and $a_{\rm cond}$ the atlas warped by the composed registration-error and target rotations. We compute global, mean-centered normalized cross-correlation (NCC) over the volume: $\rho_{\rm true}=\mathbb{E}[\operatorname{NCC}(x,a_{\rm true})]$ and $\rho_{\rm atlas}=\mathbb{E}[\operatorname{NCC}(x,a_{\rm cond})]$. The gap is $\rho_{\rm true}-\mathbb{E}[\operatorname{NCC}(x,a_{\rm shuffled})]$, where the true-pose atlases are cyclically shifted by one sample within each generation batch. It measures pose tracking above this shuffled reference, not the difference between the two displayed correlations. Each row uses 1,000 generated samples and 600 real BraTS-GLI volumes. Target-pose Euler angles are sampled independently within $[-180^\circ,180^\circ]$; registration-error angles are sampled independently within the stated bounds, composed in $zyx$ order. This is not uniform Haar sampling on SO(3). FID is the mean of central axial, coronal, and sagittal FIDs. Real volumes receive independent rotations from the same target-pose distribution. 

\begin{table}[!h]
    \centering
\caption{\textbf{Sensitivity to atlas registration.} FID ($\downarrow$), Coverage ($\uparrow$), Density ($\uparrow$), and pose-fidelity measurements on BraTS-GLI under increasing atlas rotation perturbations. Pose fidelity uses volumetric NCC and a shuffled-pose reference.}

\label{tab:atlas_registration}
\renewcommand{\arraystretch}{1.15}
\begin{tabular}{lcccccc}
\toprule
 & \multicolumn{3}{c}{\textbf{Image quality}} & \multicolumn{3}{c}{\textbf{Pose fidelity}} \\\cmidrule(lr){2-4}\cmidrule(lr){5-7}
\textbf{Registration error} & FID$\downarrow$ & Cov$\uparrow$ & Den$\uparrow$ & $\rho_{\rm true}\uparrow$ & $\rho_{\rm atlas}$ & gap$\uparrow$ \\
\midrule
Fully registered ($0^\circ$) & \textbf{21.98} & \textbf{0.983} & \textbf{1.255} & \textbf{0.888} & \textbf{0.888} & \textbf{+0.186} \\
SO(3) $\pm15^\circ$          & 23.31 & 0.968 & 1.260 & 0.859 & 0.875 & +0.156 \\
SO(3) $\pm45^\circ$          & 26.19 & 0.957 & 1.250 & 0.782 & 0.830 & +0.076 \\
SO(3) $\pm90^\circ$          & 26.85 & 0.912 & 1.137 & 0.725 & 0.782 & +0.016 \\
\bottomrule
\end{tabular}
\end{table}

\clearpage

\section{GPT Synthetic 2D Slice Generation}
\label{sec:supp_synthetic}

We generated 6{,}000 synthetic axial slices: 1{,}000 each for CT-RATE (chest CT),
Merlin (abdominal CT), RSNA-IHD (head CT), BraTS 2023 GLI (glioma MRI), ADNI (T1 brain MRI)
and internal clinical brain MRI. All use the same two-stage pipeline
(\cref{sec:supp_synth_pipeline}), with dataset-specific slice specifications
(\cref{sec:supp_synth_datasets}) derived from real scans and slices where available to
reflect the target datasets.

\subsection{Shared pipeline}
\label{sec:supp_synth_pipeline}

\paragraph{Stage 0: slice specification (code).}
For each of $N{=}1{,}000$ slots, a script samples a \emph{spec}: a JSON object containing
the display window or MR sequence, slice position, patient attributes and findings.
Seeded, logged sampling traces every image to its spec and, where applicable, source study
and slice index.

\paragraph{Depth sampling.}
Slice index $k$ is drawn uniformly from
$\{k : 0.25 \le k/D < 0.75\}$ for a $D$-slice grid. The central-half rule refers to the stored grid; empty space beyond the anatomy
can therefore shift its anatomical coverage.

\paragraph{Stage 1: prompt writing (text model).}
Specs are sent in batches of 10 to \texttt{gpt-6-sol} through the OpenAI Responses API, with a
dataset-specific system prompt (written by us, fixed per dataset). Output is constrained by a
strict JSON schema to one object per slot, holding a free-text \texttt{anatomical\_level} and
an \texttt{image\_prompt}. The Merlin and RSNA-IHD schemas add a field recording which
findings were depicted. Every system prompt requires prompts of 150--250 words that explicitly
specify:
(i)~\emph{framing}: a single axial slice in radiological convention (patient right on image
left, anterior up), centered, with a stated field-of-view fill;
(ii)~\emph{background}: every pixel outside the body or head is pure black up to the image
border, with no gradient, vignette or frame;
(iii)~\emph{contrast}: the display window (CT) or sequence weighting (MRI), translated into the
target gray level of each tissue class;
(iv)~\emph{anatomical level}: the structures visible at the specified depth, using a
dataset-specific level guide;
(v)~\emph{findings}: exactly the specified findings, with location, size and appearance under
the given contrast, or a normal slice;
(vi)~\emph{image character}: noise and resolution typical of the source data;
(vii)~\emph{negative constraints}: no text, overlays, annotations, colour, 3D rendering,
illustration, other modality, other plane or collage.
\Cref{fig:supp_synth_example} shows one spec and the prompt written from it. Median prompt
lengths are 225--261 words across datasets (\cref{tab:supp_synth_overview}).

\paragraph{Stage 2: rendering (image model).}
Each prompt is passed unchanged to \texttt{gpt-image-2.5-flare} (1024$\times$1024,
\texttt{medium} quality, one image per prompt). Post-processing is limited to 8-bit
grayscale conversion and Lanczos resampling to 256$\times$256, without cropping, masking,
intensity rescaling or registration; appearance corrections are made through prompting.
Transient API errors use exponential-backoff retries. All moderation-blocked outputs
succeeded after resubmission with identical prompts: 4 for CT-RATE, 22 for Merlin and none
for other datasets.

\paragraph{Quality control.}
We inspected 10-image pilots for each dataset, revising only the system prompt between
pilots. Merlin, RSNA-IHD and BraTS pilots were compared with their real source slices at
the same window. For all 6{,}000 final images, we checked the black background using mean
intensity in a 4-pixel border band.

\begin{table*}[t]
\caption{\textbf{GPT-generated synthetic slice datasets.}
 Dataset-specific specifications for six sets of 1,000 synthetic 256$\times$256 axial slices. All images are generated using \texttt{gpt-6-sol} for prompt construction and \texttt{gpt-image-2.5-flare} for rendering, followed by grayscale conversion and resizing. Prompt length is reported as the median number of words. Slice depth is sampled from the central half of the reference volume where applicable, except for CT-RATE.
 }

\label{tab:supp_synth_overview}
\centering
\small
\setlength{\tabcolsep}{4pt}
\begin{tabularx}{\textwidth}{@{}l l l X X r@{}}
\toprule
Dataset & Modality & Display & Spec source (real data used) & Conditioning variables & Prompt words \\
\midrule
CT-RATE & Chest CT & L-400/W1500 & none (labels sampled in code) & 0 or 1--3 of 18 CT-RATE labels; level chosen by the text model & 261 \\
Merlin & Abdominal CT & L40/W400 & 980 studies, real slice measured & age, sex, contrast phase, scanner, slice geometry, report findings & 241 \\
RSNA-IHD & Head CT & L40/W80 & 983 studies, real slice measured & slice position, tilt, head geometry, slice-level hemorrhage labels & 250 \\
BraTS GLI & Brain MRI & per-volume & 96 cases, real slice measured & sequence, brain extent, tumor subregions with location and size & 245 \\
ADNI & Brain MRI (T1) & per-volume & session table (no images) & diagnosis, field strength, visit, MNI $z$ & 244 \\
Internal & Brain MRI & per-volume & series table (no images) & sequence, protocol, depth, fat suppression; finding sampled in code & 225 \\
\bottomrule
\end{tabularx}
\end{table*}

\subsection{Per-dataset specifications}
\label{sec:supp_synth_datasets}

\paragraph{CT-RATE (chest CT).}
No reference volumes are used. Each slot is assigned findings in code: with probability 0.25
the slice is normal; otherwise 1--3 labels are drawn uniformly from the 18 CT-RATE abnormality
labels, giving 248 normal and 752 abnormal slices. The text model chooses an anatomical level
at which the assigned findings would be visible, and also chooses habitus, sex and age. The
system prompt describes non-contrast CT-RATE chest scans displayed at a fixed window of
L$-$400/W1500 ($-$1150 to $+$350\,HU). It spells out the resulting gray levels: aerated lung
very dark with visible vessels, fat and muscle light gray, and bone saturated white.

\paragraph{Merlin (abdominal CT).}
We sample uniformly from all 25{,}489 studies (train, validation and test), then from the
central half of each 5\,mm, 256$\times$256 resampled volume. The spec records distance below
the lung bases; body width and anteroposterior extent in mm, using native pixel spacing;
body-to-image width ratio; and in-body air fraction. Lung bases are the lowest slice in
the run contiguous with the scan top whose in-body air fraction exceeds 0.10. Metadata
supply age, sex, contrast phase, scanner and itemized report findings. The text model
records only findings plausible at the measured level. We use L40/W400 on the final set covering 980
studies, with 918 portal-venous-phase and 72 non-contrast slices, median age 54, and
12 paediatric patients.

\paragraph{RSNA-IHD (head CT).}
We sample uniformly from 21{,}744 RSNA 2019 Intracranial Hemorrhage stage-2 training
studies, then from the central half of native slices (about 5\,mm). Mapping slices to
DICOM SOP instances by position along the slice normal preserves source \emph{slice-level}
labels (any, epidural, intraparenchymal, intraventricular, subarachnoid, subdural). Specs
include relative position, thickness, gantry tilt from image orientation, head width and
anteroposterior extent, field-of-view fill, head fraction in 0--80\,HU, and hemorrhage
subtypes. The text model depicts exactly these subtypes, choosing lesion locations and
sizes because RSNA lacks them, guided by subtype-specific shapes (e.g.\ biconvex epidural
and crescent subdural haemorrhage). We use the source DICOM default window, L40/W80
(0--80\,HU). To correct wrapped 12-bit values (air near $+$3096 rather than $-$1000), when
the slice median is $\ge$2048 we subtract 4096 from values $\ge$2048 before measurement.
The final set contains 235 hemorrhagic slices: 113 subdural, 81 intraparenchymal,
65 intraventricular, 59 subarachnoid and 12 epidural, with overlapping subtypes.

\paragraph{BraTS 2023 GLI (glioma MRI).}
BraTS 2023 GLI re-releases the BraTS 2021 training cohort with identical preprocessing
(SRI24 registration, 1\,mm isotropic, 240$\times$240$\times$155, skull-stripped). We measure
all axial slices of 96 BraTS 2021 cases, yielding 14{,}880 (case, $z$) rows. Measurements
include brain area and left--right/anteroposterior extents; and, for the whole tumor and
each subregion (oedema, necrotic core, enhancing tumor), area, extent, hemisphere,
anteroposterior third, depth (deep, intermediate, cortical) and midline crossing.
Each slot uniformly samples a row with $0.25\le z/155<0.75$ and one of T1, T1C, T2 and
T2-FLAIR, yielding 260, 236, 233 and 271 slices, respectively. Prompts require measured
tumor locations and sizes with sequence-appropriate appearance (e.g.\ a bright enhancing
rim on T1C); 742 source slices contain tumor. Brain-free sources would produce all-black
images without an API call. Prompts require pure black backgrounds, matching skull-stripped
BraTS volumes.

\paragraph{ADNI (T1 brain MRI).}
We take 6{,}394
labelled sessions of 1{,}453 subjects from the AD-DL label files (CN 1{,}830, MCI 3{,}458,
AD 1{,}106). These are joined with field strength from the ADNI MRI metadata tables (1.5\,T
3{,}129, 3\,T 3{,}260, unknown 5); baseline sessions are matched to the screening MRI visit. A
slot draws a session uniformly and an MNI $z$ coordinate as described above. The spec holds
the diagnosis, field strength, visit month and MNI $z$. The system prompt describes
T1-weighted MP-RAGE / IR-SPGR scans preprocessed with Clinica \texttt{t1-linear}: N4 bias
correction and affine registration to MNI space at 1\,mm, with the skull \emph{not} stripped.
It also gives an MNI-$z$-to-anatomy guide, diagnosis-specific atrophy patterns for CN, MCI and
AD, the difference in appearance between 1.5\,T and 3\,T, and an age range of 55--90. The
final set contains 537 MCI, 290 CN and 173 AD slices, with 506 at 1.5\,T, 493 at 3\,T and 1 of
unknown field strength.

\paragraph{Internal clinical brain MRI.}
Free-text training-set protocols are classified as T1w, T2w, PDw, DWI, T2-FLAIR or T1-FLAIR.
We retain only native axial, non-contrast brain series, excluding reformats, post-contrast,
derived maps, susceptibility, perfusion, angiography and non-brain protocols. Slots sample
protocols proportional to their counts and slices uniformly from the central half of the
48-slice grid. Code assigns normal findings with probability 0.4; otherwise it uniformly
samples one of 15 findings, including infarcts, haemorrhage, tumors, small-vessel disease,
demyelination, hydrocephalus and atrophy. Only sequence, protocol, relative depth,
fat-suppression flag and sampled finding reach the API; no reports, images or patient data
are sent. Prompts specify clinical 1.5\,T/3\,T scans, thick slices, retained skull,
per-volume intensity scaling and sequence contrast; DWI adds lower resolution,
echo-planar grain and skull-base distortion. The final set has 264 DWI, 249 T2w,
227 T2-FLAIR, 185 T1w, 74 T1-FLAIR and 1 PDw slices; 393 are normal.

\begin{figure*}[!h]
\centering
\small
\begin{minipage}{\textwidth}
\textbf{Spec (RSNA-IHD, sampled from a real slice):}\\[2pt]
\texttt{\{"slice\_position": "68\% of the way from the most inferior slice (slice 26 of 38)",
"slice\_thickness\_mm": 5.0, "gantry\_tilt\_deg": 0, "head\_width\_mm": 150, "head\_ap\_mm": 190,
"head\_width\_fraction\_of\_image": 0.59, "brain\_density\_fraction\_of\_head": 0.77,
"hemorrhage\_on\_this\_slice": ["intraparenchymal", "intraventricular"]\}}\\[6pt]
\textbf{Prompt written by \texttt{gpt-6-sol}:}\\[2pt]
\emph{Produce exactly one realistic 2D axial non-contrast emergency head CT slice, approximately
5\,mm thick, at 68\% of a skull-base-to-vertex scan. Use radiological convention: patient right on
image left, anterior at top. Square image; centre the 150\,mm-wide, 190\,mm anteroposterior head
so its cross-section spans 59\% of image width. No gantry tilt. Brain-density tissue occupies
about 77\% of the head section. Show bodies of the lateral ventricles, corona radiata, frontal and
parietal cortex, and a slim midline falx. In a middle-aged adult, place a 2\,cm irregular acute
intraparenchymal clot in the patient's left periventricular corona radiata, image right, with a
narrow darker oedema rim. Show a small contiguous amount of bright intraventricular blood layering
in the adjacent left lateral ventricular body; mild local compression, without substantial shift.
No other hemorrhage subtype. Fixed brain window level 40\,HU, width 80\,HU: air, fat, and scalp
fat below 0\,HU black; CSF at 0--15\,HU near black; white matter at 25--30\,HU dark-mid gray
($\sim$35\%); gray matter at 35--45\,HU mid gray ($\sim$50\%); acute blood at 50--80\,HU light
gray to near white. Bone and calcifications above 80\,HU uniform white without internal detail;
scalp soft tissue a mid-gray rim. Allow moderate quantum noise and a faint occipital head holder.
Outside the head, air is pure black (\#000000) to every border, with no gradient, vignette, or
frame. Grayscale CT only: no text, overlays, arrows, watermarks, colour, 3D, illustration, MRI,
contrast, bone window, other plane, or collage.}
\end{minipage}
\caption{Example of Stage~0 (spec) and Stage~1 (prompt) for one RSNA-IHD slot passed to \texttt{gpt-image-2.5-flare}.}
\label{fig:supp_synth_example}
\end{figure*}

\paragraph{Limitations.} The GPT baseline generates independent 2D slices rather than spatially coherent volumes. Although dataset-specific prompts provide anatomical and acquisition information, generated images may differ from real data in noise, tissue contrast, anatomical level, and lesion appearance.
\end{document}